\documentclass[11pt]{article}
\usepackage{graphicx,ifthen,color,algorithm,palatino}
\usepackage{amsmath,amsthm,amssymb,amsfonts,verbatim}
\usepackage{mathrsfs,accents,setspace}
\usepackage{subcaption,caption}
\usepackage{multirow,makecell}
\usepackage{placeins}
\usepackage[authoryear]{natbib}
\usepackage[hidelinks]{hyperref}
\usepackage{soul}

\usepackage{threeparttable}
\usepackage{booktabs}
\usepackage{caption}
\usepackage{tabularx}
\usepackage{algpseudocode}
\newboolean{ShowFigures}
\newboolean{UnBlinded}
\newboolean{DoubleSpaced}
\setboolean{ShowFigures}{true}
\setboolean{UnBlinded}{true}
\setboolean{DoubleSpaced}{true}
\def\ba{\boldsymbol{a}}
\def\bdb{\boldsymbol{b}}

\def\bq{\boldsymbol{q}}
\def\br{\boldsymbol{r}}

\def\bw{\boldsymbol{w}}
\def\bx{\boldsymbol{x}}
\def\by{\boldsymbol{y}}
\def\bz{\boldsymbol{z}}
\def\bA{\boldsymbol{A}}

\def\bD{\boldsymbol{D}}

\def\bI{\boldsymbol{I}}

\def\bR{\boldsymbol{R}}

\def\bW{\boldsymbol{W}}
\def\bX{\boldsymbol{X}}

\def\bZ{\boldsymbol{Z}}

\def\bbeta{\boldsymbol{\beta}}
\def\bgamma{\boldsymbol{\gamma}}
\def\bdelta{\boldsymbol{\delta}}

\def\btheta{\boldsymbol{\theta}}

\def\blambda{\boldsymbol{\lambda}}

\def\diag{\mbox{diag}}

\begin{document}

\ifthenelse{\boolean{DoubleSpaced}}{\setstretch{1.5}}{}

\centerline{\Large\bf Grouped Shrinkage and Sparsification for Time-Varying} 
\centerline{\Large\bf Parameter Models}
\ifthenelse{\boolean{UnBlinded}}{
\vskip4mm
\centerline{\normalsize\sc Yuekun Ma$^1$, Luca Maestrini$^2$ and Robert G. Clark$^2$}
\vskip5mm
\centerline{\textit{$^1$School of Mathematics and Statistics, University of Melbourne}}{}

\centerline{\textit{$^2$Research School of Finance, Actuarial Studies and Statistics, Australian National University}}}{}

\vskip6mm

\centerline{\large\bf Abstract}
\vskip2mm

{
Time-varying parameter (TVP) models provide a flexible framework for capturing changes in economic relationships over time, but models with many covariates require effective shrinkage and variance selection. Existing shrinkage approaches, however, typically do not account for group structure among covariates. We extend the TVP framework by developing MCMC algorithms for the grouped horseshoe and adaptive grouped horseshoe priors, allowing economically meaningful and natural time series group structures to be incorporated into posterior shrinkage. We further extend a variable selection procedure called 
\textit{signal adaptive variable selector} to perform group selection and selection within groups. Simulation studies show that the proposed priors and selectors can improve selection accuracy while maintaining competitive estimation and forecasting performance. In an empirical application to quarterly U.S. GDP growth, the adaptive grouped horseshoe prior combined with the proposed selector identifies economically relevant predictor groups and provides an interpretable distinction between static and time varying effects.
}


\section{Introduction}

\label{cha:intro}
Time-varying parameter (TVP) models are widely used in econometrics to capture changes in economic relationships over time. For example, \citet{belmonte2014l} employ a TVP specification based on a generalized Phillips curve to forecast inflation in the European Union, highlighting the importance of allowing model parameters to evolve over time.
However, TVP models raise two important challenges when the number of covariates is large relative to the available sample size. First, the resulting parameter proliferation can lead to substantial overfitting \citep{belmonte2014l}, particularly when all coefficients are allowed to vary over time \citep{bitto2019achieving}. Second, empirical evidence suggests that only a relatively small subset of coefficients typically requires time variation \citep{lopes2016parsimony}, so allowing unrestricted dynamics may entail a considerable loss of statistical efficiency. Unlike standard linear regression, a TVP regression coefficient evolves according to $\beta_{tj}=\beta_{t-1,j}+w_{tj}$, with $w_{tj}\sim \mathcal{N}(0,\theta_j)$, where $j$ indexes covariates and $t$ indexes time. The process variance $\theta_j$ governs the degree of time variation, with $\theta_j=0$ implying that the corresponding coefficient is static. Determining which process variances are nonzero is commonly referred to as the variance selection problem. Effective TVP modeling therefore requires addressing both variable selection and variance selection to mitigate overfitting and improve statistical efficiency.

Within the Bayesian framework, shrinkage priors provide an effective approach to controlling overparameterization in TVP models, particularly when these models are viewed as special cases of state space models \citep{fruhwirth2010stochastic,nakajima2013bayesian,belmonte2014l}. A key development is the non-centered reparameterization of \citet{fruhwirth2010stochastic}, which recasts variance selection as a variable selection problem. Under this representation, hierarchical shrinkage priors can be imposed on the process-variance components to favor static coefficients, while a separate shrinkage layer on the static coefficients encourages sparsity in the regression effects. This formulation therefore distinguishes among time-varying effects, static but negligible effects, and substantively important static effects.

Under the framework of \citet{fruhwirth2010stochastic}, shrinkage and variable selection methods developed for regression models can be naturally extended to TVP models. For example, \citet{belmonte2014l} employ the Bayesian Lasso \citep{park2008bayesian}, whereas \citet{bitto2019achieving} consider normal-gamma priors \citep{brown2010inference} and develop the more general triple-gamma class, which includes the horseshoe prior \citep{carvalho2010horseshoe}. This connection follows from hierarchical representations of the horseshoe prior involving gamma and inverse-gamma distributions \citep{cadonna2020triple}. The horseshoe prior is particularly attractive because its heavy tails provide robustness to large signals and mitigate the over-shrinkage associated with the Bayesian Lasso \citep{carvalho2009handling,carvalho2010horseshoe}. Moreover, unlike priors such as R2-D2, which are formulated through the coefficient of determination in regression models \citep{Zhang03042022}, the horseshoe prior can be incorporated directly into the TVP framework and remains computationally convenient relative to discrete mixture specifications such as spike-and-slab priors. To incorporate group structure, \citet{xu2016bayesian} propose the grouped horseshoe prior, which induces group-level shrinkage, together with a hierarchical extension that additionally accommodates within-group heterogeneity. We refer to this extension as the adaptive grouped horseshoe prior. Statistical properties of grouped horseshoe formulations are studied by \citet{he2025grouped}.

Although \citet{bitto2019achieving} develop a general framework for incorporating shrinkage priors into TVP models, their approach assesses time variation primarily through the modality of the posterior distribution of the square root of the process variance. Shrinkage priors, however, are continuous and therefore do not generally yield exactly sparse posterior summaries, so an additional decision rule is required for variable and variance selection \citep{carvalho2010horseshoe}. To address this issue, \citet{huber2021inducing} apply the signal adaptive variable selector (SAVS) proposed by \citet{ray2018signal} as a post-processing sparsification procedure for TVP models and demonstrate its advantages in both simulation studies and empirical applications. Because SAVS is computationally inexpensive, they apply it separately to each retained MCMC draw, allowing posterior uncertainty to be propagated through the sparsification step. This draw-by-draw implementation is particularly relevant in TVP models because the selection rule depends on latent states, and ignoring uncertainty in these latent quantities may adversely affect inference \citep{puelz2017variable}.

However, the existing literature on shrinkage priors for TVP models generally does not exploit group structure, and group-based post-processing selection procedures for TVP models remain largely unexplored. Such structure arises naturally in economic applications, where variables belonging to the same economic category, seasonal dummy variables, and lagged predictors can be meaningfully treated as groups. To address this limitation, we develop MCMC algorithms that incorporate the grouped horseshoe and adaptive grouped horseshoe priors into TVP models. We further extend SAVS to accommodate group selection and bi-level selection, drawing on the adaptive group lasso of \citet{wang2008note} and the adaptive sparse group lasso of \citet{fang2015bi}, respectively. While group selection identifies relevant groups of variables, bi-level selection simultaneously identifies relevant groups and selects individual variables within the retained groups, thereby inducing sparsity at both the group and within-group levels.

The paper is organized as follows. Section~\ref{sec:Bayes_MCMC} reviews the shrinkage framework for TVP models and extends existing MCMC methods to accommodate the grouped horseshoe and adaptive grouped horseshoe priors. Section~\ref{Sparsity} reviews SAVS and its application to TVP models, and then introduces the proposed extensions for group and bi-level selection. Section~\ref{Sec:Simulation} evaluates the proposed priors and selectors through simulation studies in both linear regression and TVP settings. We begin with linear regression because the proposed selectors apply more generally to models equipped with shrinkage priors, and the simpler regression framework provides a natural benchmark for assessing their selection properties before extending the analysis to TVP models. Section~\ref{sec:real-data} presents an empirical application to quarterly U.S. GDP growth using FRED-QD data. Additional computational details, simulation results, and data descriptions are provided in the Appendix. Section~\ref{sec:discuss} concludes with a discussion
of the proposed method and directions for future research.

To facilitate posterior computation, we exploit hierarchical prior representations that yield fully conjugate Gibbs sampling steps and thus improve computational efficiency, as discussed by \citet{cadonna2020triple}. For these we make use of the following distributions. With $\mathcal{N}(\mu,\sigma^2)$ we denote the normal distribution with mean $\mu$ and variance $\sigma^2$, with $\mathcal{G}(\alpha,\beta)$ the gamma distribution with shape parameter $\alpha$ and rate parameter $\beta$, with $\mathcal{IG}(\alpha,\beta)$ the inverse-gamma distribution with shape parameter $\alpha$ and scale parameter $\beta$, and with $\mathcal{C}^+(\mu,\sigma)$ the half-Cauchy distribution with location parameter $\mu$ and scale parameter $\sigma$. We also make use of the generalized inverse Gaussian distribution, denoted by $\mathrm{GIG}(k,a,b)$ with $a>0$ and $b>0$, with density
\[
\pi(y \mid k,a,b)
=
\frac{(a/b)^{k/2}}{2K_k(\sqrt{ab})}
y^{k-1}
\exp\{-(ay+b/y)/2\},
\qquad y>0,
\]
where $K_k(\cdot)$ denotes the modified Bessel function of the second kind of order $k$.

\section{Bayesian Inference with Three Variants of the Horseshoe Prior}
\label{sec:Bayes_MCMC}

\subsection{Review of the shrinkage framework for TVP models}
\label{TVP.framework}

The TVP model can be written as a regression with coefficients $\bbeta_t$ evolving according to random walks. For ease of exposition, we consider a univariate response $y_t$ observed for $t=1,\ldots,T$. Extensions to multivariate settings are discussed by \citet{bitto2019achieving}. We assume that the elements of $\bbeta_t$ follow independent random walks and that the observation errors are homoscedastic. Correlated state innovations can be accommodated as in \citet{eisenstat2016stochastic}, while heteroscedasticity can be incorporated through a stochastic volatility specification \citep{Jacquier01101994}. The covariates are assumed to be standardized to have zero mean and unit variance. The model is given by
\begin{equation}
\begin{array}{c}
    y_t = \bx_t^\top \bbeta_t + \epsilon_t, \qquad \epsilon_t \sim \mathcal{N}(0,\sigma^2),\\
    \bbeta_t = \bbeta_{t-1} + \bw_t, \qquad \bw_t \sim \mathcal{N}(\mathbf{0},\bD_{\btheta}),
\end{array}
\label{TVP.RW}
\end{equation}
where $\bx_t$ is a $p$-dimensional vector of covariates, $\bbeta_t$ is the corresponding vector of time-varying coefficients, $\bw_t$ denotes the state innovations, and $\bD_{\btheta}=\operatorname{diag}(\theta_1,\ldots,\theta_p)$ is the process variance matrix. The initial state is assigned the prior $\bbeta_0\sim\mathcal{N}(\bbeta,\bD_{\btheta})$, where $\bbeta$ denotes the vector of static coefficients. For the observation variance, we specify
\begin{equation*}
    \sigma^2 \mid C_0 \sim \mathcal{IG}(c_0,C_0), \qquad
    C_0 \sim \mathcal{G}(g_0,G_0).
\end{equation*}
Following \citet{bitto2019achieving}, we set $c_0=2.5$, $g_0=5$, and $G_0=10/3$ throughout.

A key contribution of \citet{bitto2019achieving} is to show that the TVP model can be expressed as a linear regression after applying the non-centered reparameterization of \citet{fruhwirth2010stochastic}. This representation recasts shrinkage of the square roots of the process variances as a standard regression selection problem. Specifically, define $p$ independent standardized latent random walks, $\tilde{\bbeta}_t=\tilde{\bbeta}_{t-1}+\tilde{\bw}_t$, where $\tilde{\bw}_t\sim\mathcal{N}(\mathbf{0},\bI_p)$ and $\tilde{\bbeta}_0\sim\mathcal{N}(\mathbf{0},\bI_p)$. Using the transformation $\bbeta_t=\bbeta+\diag(\sqrt{\theta_1},\ldots,\sqrt{\theta_p})\tilde{\bbeta}_t$, the TVP model in \eqref{TVP.RW} can be written as
\begin{align}
\begin{split}
    y_t
    &= \bx_t^\top\bbeta
    + \bx_t^\top\diag(\sqrt{\theta_1},\ldots,\sqrt{\theta_p})\tilde{\bbeta}_t
    + \epsilon_t \\
    &= \bz_t\bgamma+\epsilon_t,
\end{split}
\label{non-center}
\end{align}
where $\bz_t=(x_{t1},\ldots,x_{tp},x_{t1}\tilde{\beta}_{1t},\ldots,x_{tp}\tilde{\beta}_{pt})$ and $\bgamma=(\beta_1,\ldots,\beta_p,\sqrt{\theta_1},\ldots,\sqrt{\theta_p})^\top$. Hence, the non-centered representation allows shrinkage priors developed for linear regression to be applied directly to both the static coefficients $\beta_j$ and the process standard deviations $\sqrt{\theta_j}$. Shrinking $\sqrt{\theta_j}$ toward zero favors a static coefficient, whereas shrinking $\beta_j$ toward zero reduces the corresponding static effect.

\subsection{Posterior Computation via MCMC}
\label{MCMC}

Our focus is on the horseshoe prior (HS) and its grouped variants. Relative to the Dirichlet--Laplace prior \citep{Bhattacharya02102015}, the HS is more robust to large signals \citep{carvalho2010horseshoe}. The exponential tails of the Dirichlet--Laplace prior may induce excessive shrinkage of large coefficients, whereas the HS combines strong shrinkage near zero with sufficiently heavy tails to accommodate large signals. Unlike the R2--D2 prior \citep{Zhang03042022}, the HS can be incorporated directly into the present TVP framework. Since the R2--D2 prior is formulated through the coefficient of determination in linear regression, its extension to time series settings is less immediate in the presence of serial dependence and time-varying coefficients. Furthermore, compared with discrete mixture priors, such as spike-and-slab priors, the HS is absolutely continuous and is therefore more convenient for posterior computation \citep{carvalho2009handling}.

The standard HS, however, does not exploit group structure among covariates. To incorporate this information, we extend the grouped horseshoe prior (GHS) of \citet{xu2016bayesian} to TVP models, allowing coefficients and the square roots of their process variances to share group-specific shrinkage parameters. The GHS induces common shrinkage within each group but does not accommodate within-group heterogeneity. We therefore also consider the hierarchical extension of \citet{xu2016bayesian}, which introduces coefficient-specific local scales within each group. We refer to this specification as the \emph{adaptive grouped horseshoe} prior (AGHS). The AGHS combines group-level information sharing with coefficient-specific adaptivity, allowing strong signals within an otherwise strongly shrunk group to escape excessive shrinkage.

In the following, we develop MCMC algorithms for three variants of the horseshoe prior: the standard horseshoe prior (HS) in Section~\ref{HS}, the grouped horseshoe prior (GHS) in Section~\ref{GHS}, and the adaptive grouped horseshoe prior (AGHS) in Section~\ref{AGHS}.

\subsubsection{Horseshoe Prior}
\label{HS}

We begin by specifying the hierarchical TVP model with a standard HS prior (HS--TVP). Let $\lambda_{\theta_j}$ and $\lambda_{\beta_j}$ denote the local shrinkage parameters associated with $\sqrt{\theta_j}$ and $\beta_j$, respectively, for $j=1,\ldots,p$. For the square roots of the process variances, we assume
\begin{equation*}
    \sqrt{\theta_j} \mid \lambda_{\theta_j} \sim \mathcal{N}(0,\lambda_{\theta_j}^2),\quad
    \lambda_{\theta_j} \mid \tau_\theta \sim \mathcal{C}^+(0,\tau_{\theta}),\quad
    \tau_{\theta} \sim \mathcal{C}^+(0,1),
\end{equation*}
for $j=1,\ldots,p$, where $\tau_\theta$ is a global shrinkage parameter. Similarly, for the static coefficients, we specify
\begin{equation*}
    \beta_j \mid \lambda_{\beta_j} \sim \mathcal{N}(0,\lambda_{\beta_j}^2),\quad
    \lambda_{\beta_j} \mid \tau_{\beta} \sim \mathcal{C}^+(0,\tau_{\beta}),\quad
    \tau_{\beta} \sim \mathcal{C}^+(0,1),
\end{equation*}
for $j=1,\ldots,p$, where $\tau_\beta$ denotes the global shrinkage parameter for the static coefficient layer. To facilitate posterior computation, we introduce auxiliary variables. Specifically, let $\xi_{\theta_j}$, $j=1,\ldots,p$, and $\nu_\theta$ denote the auxiliary variables associated with the process-variance component, and let $\xi_{\beta_j}$, $j=1,\ldots,p$, and $\nu_\beta$ denote the auxiliary variables associated with the static-coefficient component. Following \citet{cadonna2020triple}, the HS--TVP model admits the following hierarchical gamma-mixture representation:
\begin{equation*}
\begin{array}{c}
    \sqrt{\theta_j}\mid \lambda_{\theta_j} \sim \mathcal{N}(0,\lambda_{\theta_j}^2), \\[1.5ex]
    \lambda_{\theta_j}^2 \mid \xi_{\theta_j} \sim \mathcal{G}\left(\frac{1}{2},\xi_{\theta_j}\right), \quad
    \xi_{\theta_j}\mid \tau_\theta \sim \mathcal{G}\left(\frac{1}{2},\tau_\theta^2\right), \\[1.5ex]
    \tau_{\theta}^2 \mid \nu_\theta\sim \mathcal{G}\left(\frac{1}{2},\nu_\theta\right), \quad
    \nu_\theta  \sim \mathcal{G}\left(\frac{1}{2},1\right), \\[3ex]
    \beta_j\mid \lambda_{\beta_j} \sim \mathcal{N}(0,\lambda_{\beta_j}^2), \\[1.5ex]
    \lambda_{\beta_j}^2 \mid \xi_{\beta_j} \sim \mathcal{G}\left(\frac{1}{2},\xi_{\beta_j}\right), \quad
    \xi_{\beta_j}\mid \tau_\beta \sim \mathcal{G}\left(\frac{1}{2},\tau_\beta^2\right), \\[1.5ex]
    \tau_{\beta}^2 \mid \nu_\beta \sim \mathcal{G}\left(\frac{1}{2},\nu_\beta\right), \quad
    \nu_\beta \sim \mathcal{G}\left(\frac{1}{2},1\right),
\end{array}
\end{equation*}
for $j=1,\ldots,p$. An MCMC sampling procedure for fitting this  model is provided in Appendix~\ref{app:HSTVP}, and is listed as Algorithm~1. 

Here, we emphasize two differences with respect to the existing literature related to this topic. First, in contrast to the algorithm of \citet{huber2021inducing}, which uses a common global shrinkage parameter for both the static coefficients and the square roots of the process variances, we maintain two independent hierarchical shrinkage layers, as in \citet{bitto2019achieving}. This specification is more flexible, since it avoids imposing an excessive tendency toward sparsity on the static coefficients. Second, relative to the algorithm of \citet{bitto2019achieving}, we employ a hierarchical representation of the HS. This representation leads to conditionally conjugate Gibbs sampling steps and avoids the Metropolis--Hastings step used by \citet{bitto2019achieving} to sample the global shrinkage parameter.

\subsubsection{Grouped horseshoe prior}
\label{GHS}

Suppose that the $p$ covariates are partitioned into $G$ mutually exclusive groups, where group $g$ has size $s_g$ and $\sum_{g=1}^G s_g = p$. We index the covariates within group $g$ by $i=1,\ldots,s_g$. For each group $g=1,\ldots,G$, let $\lambda_{\theta_g}$ and $\lambda_{\beta_g}$ denote the group-specific local shrinkage parameters associated with $\sqrt{\theta_{gi}}$ and $\beta_{gi}$, respectively. The hierarchical specification of the TVP model under the GHS is given by
\begin{equation*}
    \begin{array}{c}
         \sqrt{\theta_{gi}} \mid \lambda_{\theta_g} 
         \sim \mathcal{N}(0,\lambda_{\theta_g}^2), \quad  
         \lambda_{\theta_g} \mid \tau_{\theta} 
         \sim \mathcal{C}^+(0,\tau_{\theta}), \quad
         \tau_{\theta} \sim \mathcal{C}^+(0,1), \\[1.5ex]
         
         \beta_{gi} \mid \lambda_{\beta_g} 
         \sim \mathcal{N}(0,\lambda_{\beta_g}^2), \quad 
         \lambda_{\beta_g} \mid \tau_{\beta} 
         \sim \mathcal{C}^+(0,\tau_{\beta}), \quad 
         \tau_{\beta} \sim \mathcal{C}^+(0,1),
    \end{array}
\end{equation*}
for $i=1,\ldots,s_g$ and $g=1,\ldots,G$. This specification induces group-wise shrinkage by assigning a common local scale parameter to all coefficients within the same group. Let $\xi_{\theta_g}$, $g=1,\ldots,G$, and $\nu_\theta$ denote the auxiliary variables associated with the process-variance layer. Similarly, let $\xi_{\beta_g}$, $g=1,\ldots,G$, and $\nu_\beta$ denote the auxiliary variables associated with the static-coefficient layer. Following the hierarchical representation in \citet{cadonna2020triple}, the hierarchical TVP model with grouped horseshoe prior (GHS--TVP) can be written as
\begin{equation*}
\begin{array}{c}
    \sqrt{\theta_{gi}} \mid \lambda_{\theta_g} 
    \sim \mathcal{N}(0,\lambda_{\theta_g}^2), \\[1.5ex]
    \lambda_{\theta_g}^2 \mid \xi_{\theta_g} 
    \sim \mathcal{G}\left(\frac{1}{2},\xi_{\theta_g}\right), \quad
    \xi_{\theta_g} \mid \tau_\theta 
    \sim \mathcal{G}\left(\frac{1}{2},\tau_\theta^2\right), \\[1.5ex]
    \tau_{\theta}^2 \mid \nu_\theta 
    \sim \mathcal{G}\left(\frac{1}{2},\nu_\theta\right), \quad
    \nu_\theta 
    \sim \mathcal{G}\left(\frac{1}{2},1\right), \\[3ex]
    \beta_{gi} \mid \lambda_{\beta_g} 
    \sim \mathcal{N}(0,\lambda_{\beta_g}^2), \\[1.5ex]
    \lambda_{\beta_g}^2 \mid \xi_{\beta_g} 
    \sim \mathcal{G}\left(\frac{1}{2},\xi_{\beta_g}\right), \quad
    \xi_{\beta_g} \mid \tau_\beta 
    \sim \mathcal{G}\left(\frac{1}{2},\tau_\beta^2\right), \\[1.5ex]
    \tau_{\beta}^2 \mid \nu_\beta 
    \sim \mathcal{G}\left(\frac{1}{2},\nu_\beta\right), \quad
    \nu_\beta 
    \sim \mathcal{G}\left(\frac{1}{2},1\right),
\end{array}
\end{equation*}
for $i=1,\ldots,s_g$ and $g=1,\ldots,G$. Posterior computation for the GHS--TVP model can be obtained by modifying Algorithm~1 in Appendix~\ref{app:HSTVP} and taking the following steps into account, with the key difference that the local shrinkage parameters are shared across covariates within the same group:
\begin{itemize}
    \item \textit{Sampling the group-specific local shrinkage parameters.} 
    For each group $g=1,\ldots,G$,
    \[
    \lambda_{\theta_g}^2 \mid \xi_{\theta_g},\theta_{g1},\ldots,\theta_{g s_g}
    \sim
    \mathrm{GIG}\left(
    \frac{1-s_g}{2},
    2\xi_{\theta_g},
    \sum_{i=1}^{s_g}\theta_{gi}
    \right),
    \]
    \[
    \lambda_{\beta_g}^2 \mid \xi_{\beta_g},\beta_{g1},\ldots,\beta_{g s_g}
    \sim
    \mathrm{GIG}\left(
    \frac{1-s_g}{2},
    2\xi_{\beta_g},
    \sum_{i=1}^{s_g}\beta_{gi}^2
    \right).
    \]

    \item \textit{Sampling the global shrinkage parameters.}
    The full conditional distributions of the global shrinkage parameters are
    \[
    \tau_{\theta}^2 \mid \xi_{\theta_1},\ldots,\xi_{\theta_G},\nu_\theta
    \sim
    \mathcal{G}\left(
    \frac{1+G}{2},
    \nu_\theta+\sum_{g=1}^G\xi_{\theta_g}
    \right),
    \]
    \[
    \tau_{\beta}^2 \mid \xi_{\beta_1},\ldots,\xi_{\beta_G},\nu_\beta
    \sim
    \mathcal{G}\left(
    \frac{1+G}{2},
    \nu_\beta+\sum_{g=1}^G\xi_{\beta_g}
    \right).
    \]

    \item \textit{Sampling the auxiliary variables.} 
    For each group $g=1,\ldots,G$,
    \[
    \xi_{\theta_g} \mid \lambda_{\theta_g},\tau_\theta
    \sim
    \mathcal{G}(1,\lambda_{\theta_g}^2+\tau_\theta^2),
    \quad
    \xi_{\beta_g} \mid \lambda_{\beta_g},\tau_\beta
    \sim
    \mathcal{G}(1,\lambda_{\beta_g}^2+\tau_\beta^2).
    \]
\end{itemize}

\subsubsection{Adaptive Grouped Horseshoe Prior}
\label{AGHS}

Let $\delta_{gi}$ and $\eta_{gi}$ denote the coefficient-specific within-group shrinkage parameters associated with $\sqrt{\theta_{gi}}$ and $\beta_{gi}$, respectively, for $i=1,\ldots,s_g$ and $g=1,\ldots,G$. The hierarchical specification of the TVP model under our proposed AGHS prior is given by
\begin{equation*}
    \begin{array}{c}
    \sqrt{\theta_{gi}} \mid \lambda_{\theta_g},\delta_{gi}
    \sim \mathcal{N}(0,\lambda_{\theta_g}^2\delta_{gi}^2), \quad
    \lambda_{\theta_g} \mid \tau_{\theta}
    \sim \mathcal{C}^+(0,\tau_{\theta}), \quad
    \tau_{\theta} \sim \mathcal{C}^+(0,1), \quad
    \delta_{gi} \sim \mathcal{C}^+(0,1), \\[1.5ex]

    \beta_{gi} \mid \lambda_{\beta_g},\eta_{gi}
    \sim \mathcal{N}(0,\lambda_{\beta_g}^2\eta_{gi}^2), \quad
    \lambda_{\beta_g} \mid \tau_{\beta}
    \sim \mathcal{C}^+(0,\tau_{\beta}), \quad
    \tau_{\beta} \sim \mathcal{C}^+(0,1), \quad
    \eta_{gi} \sim \mathcal{C}^+(0,1),
    \end{array}
\end{equation*}
for $i=1,\ldots,s_g$ and $g=1,\ldots,G$. Let $\xi_{\theta_g}$, $\kappa_{gi}$, and $\nu_\theta$ denote the auxiliary variables associated with the process-variance layer. Similarly, let $\xi_{\beta_g}$, $\zeta_{gi}$, and $\nu_\beta$ denote the auxiliary variables associated with the static-coefficient layer. Following the hierarchical representation in \citet{cadonna2020triple}, the TVP model with adaptive grouped horseshoe prior (AGHS--TVP) is given by
\begin{equation*}
\begin{array}{c}
    \sqrt{\theta_{gi}} \mid \lambda_{\theta_g},\delta_{gi}
    \sim \mathcal{N}(0,\lambda_{\theta_g}^2\delta_{gi}^2), \\[1.2ex]

    \lambda_{\theta_g}^2 \mid \xi_{\theta_g}
    \sim \mathcal{G}\left(\frac{1}{2},\xi_{\theta_g}\right), \quad
    \xi_{\theta_g} \mid \tau_\theta
    \sim \mathcal{G}\left(\frac{1}{2},\tau_\theta^2\right), \\[1.2ex]

    \delta_{gi}^2 \mid \kappa_{gi}
    \sim \mathcal{G}\left(\frac{1}{2},\kappa_{gi}\right), \quad
    \kappa_{gi}
    \sim \mathcal{G}\left(\frac{1}{2},1\right), \\[1.2ex]

    \tau_{\theta}^2 \mid \nu_\theta
    \sim \mathcal{G}\left(\frac{1}{2},\nu_\theta\right), \quad
    \nu_\theta
    \sim \mathcal{G}\left(\frac{1}{2},1\right),
\end{array}
\end{equation*}

\begin{equation*}
\begin{array}{c}
    \beta_{gi} \mid \lambda_{\beta_g},\eta_{gi}
    \sim \mathcal{N}(0,\lambda_{\beta_g}^2\eta_{gi}^2), \\[1.2ex]

    \lambda_{\beta_g}^2 \mid \xi_{\beta_g}
    \sim \mathcal{G}\left(\frac{1}{2},\xi_{\beta_g}\right), \quad
    \xi_{\beta_g} \mid \tau_\beta
    \sim \mathcal{G}\left(\frac{1}{2},\tau_\beta^2\right), \\[1.2ex]

    \eta_{gi}^2 \mid \zeta_{gi}
    \sim \mathcal{G}\left(\frac{1}{2},\zeta_{gi}\right), \quad
    \zeta_{gi}
    \sim \mathcal{G}\left(\frac{1}{2},1\right), \\[1.2ex]

    \tau_{\beta}^2 \mid \nu_\beta
    \sim \mathcal{G}\left(\frac{1}{2},\nu_\beta\right), \quad
    \nu_\beta
    \sim \mathcal{G}\left(\frac{1}{2},1\right),
\end{array}
\end{equation*}
for $i=1,\ldots,s_g$ and $g=1,\ldots,G$. This model can be fitted using the MCMC sampling scheme listed as Algorithm~4 in Appendix~\ref{app:AGHSTVP}.

\section{Sparsification}
\label{Sparsity}

\subsection{Review of Signal Adaptive Variable Selector}
\label{review.SAVS}

Sparsification can improve both interpretability and forecasting performance in models equipped with shrinkage priors. A number of Bayesian variable selection procedures have been proposed for this purpose; see, for example, \citet{rovckova2014emvs} and \citet{hahn2015decoupling}. However, posterior inference under shrinkage priors is often already computationally intensive, and an additional sparsification step can further increase the computational burden, particularly when tuning parameters are chosen by cross-validation. We therefore follow \citet{huber2021inducing} and adopt the signal adaptive variable selector (SAVS) of \cite{ray2018signal}, a computationally efficient post-processing procedure for selecting variables and variance components; see also \cite{degani2022sparse} for an application of SAVS to linear mixed models. 

To motivate the use of SAVS in our prior framework, we begin by analyzing its variable selection performance in linear regression. We consider Bayesian linear regression modeling with design matrix $\bX\in\mathbb{R}^{N\times p}$ and a vector of regression coefficients $\bbeta$ of length $p$, where $\bX_j$ denotes the $j$th column of $\bX$, and $\beta_j$ is the corresponding regression coefficient and $j$th element of $\bbeta$. Given a shrinkage posterior mean $\hat{\bbeta}$ of $\bbeta$ obtained by imposing a shrinkage prior on $\bbeta$, \citet{hahn2015decoupling} and \citet{ray2018signal} induce sparsity by obtaining the SAVS estimate
\begin{equation}
\label{optim.SAVS}
    \hat{\boldsymbol{\beta}^*}=\arg\min_{\bbeta}\frac{1}{2}\|\bX\hat{\bbeta}-\bX\bbeta\|^2+\sum_{j=1}^p \mu_j |\beta_j|,
\end{equation}
which has the form of an adaptive lasso problem \citep{zou2006adaptive} and yields a sparse approximation $\hat{\boldsymbol{\beta}^*}$ to $\hat{\bbeta}$. Here $\|\cdot\|$ denotes the Euclidean norm, and the tuning weights $\mu_j\geq 0$ control the degree of penalization applied to individual coefficients. In the special case where $N=p$, $\bX$ is orthogonal, and $\mu_j=\mu$ for all $j$, the solution reduces to the soft-thresholding estimator $\hat{\beta}_j^{*}=\operatorname{sign}(\hat{\beta}_j)(|\hat{\beta}_j|-\mu)_{+}$, where $(a)_{+}=\max(0,a)$. More generally, \eqref{optim.SAVS} can be solved using standard iterative algorithms for penalized regression \citep{zou2006adaptive,friedman2007pathwise}. Using coordinate descent initialized at $\hat{\bbeta}$, \citet{ray2018signal} show that a single iteration of such algorithms yields $\hat{\beta}_j^{*}=\operatorname{sign}(\hat{\beta}_j)\|\bX_j\|^{-2}\left(|\hat{\beta}_j|\|\bX_j\|^2-\mu_j\right)_{+}$. Thus, SAVS can be interpreted as a one-step coordinate descent approximation to the adaptive lasso objective in \eqref{optim.SAVS}, initialized at the shrinkage posterior mean.

A practical issue is the choice of the $p$ tuning weights, since cross-validation can become computationally expensive when $p$ is large. To avoid this additional tuning step, \citet{ray2018signal} propose constructing the weights directly from the shrinkage estimator $\hat{\bbeta}$. The underlying idea is that the posterior mean strongly shrinks noise coefficients toward zero while preserving larger signals. They therefore set $\mu_j=1/|\hat{\beta}_j|^2$ for $j=1,\ldots,p$, so that coefficients with larger posterior means receive less penalization. More generally, \citet{ray2018signal} consider $\mu_j=1/|\hat{\beta}_j|^\kappa$ and recommend $\kappa=2$ as a default choice.

The application of SAVS to TVP models follows directly from the regression representation in \eqref{non-center}. For each $j=1,\ldots,p$ and $t=1,\ldots,T$, the non-centered formulation introduces the dynamic covariate $x_{tj}\tilde{\beta}_{jt}$ associated with the process standard deviation $\sqrt{\theta_j}$. Hence, SAVS can be applied to both the static coefficients and the process-variance components. Let $\hat{\bgamma}$ denote the posterior mean of $\bgamma=(\beta_1,\ldots,\beta_p,\sqrt{\theta_1},\ldots,\sqrt{\theta_p})^\top$, and let $\hat{\bgamma}^{*}$ denote the corresponding SAVS estimate. For each $t=1,\ldots,T$, define
$\bz_t=[\bx_t^\top,(\tilde{\bbeta}_t\odot\bx_t)^\top] \in \mathbb{R}^{1\times 2p}$,
where $\odot$ denotes element-wise multiplication,
and let $\bZ=(\bz_1^\top,\ldots,\bz_T^\top)^\top \in \mathbb{R}^{T \times 2p}$,
with $\bZ_j$ denoting the $j$th column of $\bZ$. Conditional on the standardized random walks
$\tilde{\bbeta}_t$, $t=1,\ldots,T$, SAVS can then be applied directly to the reformulated regression model. The resulting procedure is summarized in Algorithm~\ref{alg:SAVS} of Appendix~\ref{appendix:algs}.

\citet{ray2018signal} provide a theoretical justification of SAVS and demonstrate strong empirical performance in both simulation studies and real-data applications. However, as noted by \citet{huber2021inducing}, applying Algorithm~\ref{alg:SAVS} only to the posterior mean does not propagate posterior uncertainty into the resulting sparse estimate. This issue is particularly relevant in TVP models because the design matrix $\bZ$ contains the dynamic covariate $x_{tj}\tilde{\beta}_{jt}$ and therefore depends on the latent states. Approximating these latent quantities by plug-in estimates, such as posterior means, may understate uncertainty, as emphasized by \citet{puelz2017variable}. To address this issue, \citet{huber2021inducing} apply Algorithm~\ref{alg:SAVS} separately to each retained MCMC draw, replacing both $\bgamma$ and $\bZ$ by their corresponding draw-specific values. In this way, uncertainty in both the coefficients and the latent-state-dependent design matrix is propagated through the sparsification step. The resulting draw-specific sparse models can be used to construct posterior inclusion probabilities (PIPs), while forecasts are obtained by averaging across sparsified MCMC draws in a manner analogous to Bayesian model averaging. Their results show that this draw-by-draw sparsification can improve forecasting performance relative to shrinkage alone while maintaining strong selection accuracy in TVP models and remaining computationally tractable. We adopt this strategy when applying SAVS and its proposed extensions to TVP models, thereby accounting for posterior uncertainty in the sparsification step.

\subsection{Extension to Signal Adaptive Variable Selector}

\subsubsection{Grouped Adaptive Variable Selector}
\label{GAVS}

We now replace the objective in \eqref{optim.SAVS} with an adaptive group lasso criterion \citep{wang2008note}. Let $\hat{\bbeta}=(\hat{\bbeta}_1^\top,\ldots,\hat{\bbeta}_G^\top)^\top$ denote the posterior mean partitioned into $G$ groups, and let $\bX_g$ denote the design submatrix associated with $\bbeta_g$. We define the grouped sparse estimator as
\begin{equation}
\label{GAVS.optim}
    \min_{\bbeta} 
    \frac{1}{2}\|\bX\hat{\bbeta}-\bX\bbeta\|^2
    +
    \sum_{g=1}^G \mu_g\|\bbeta_g\|,
\end{equation}
where $\mu_g$ is an adaptive group-specific penalty weight. The adaptive group lasso is typically solved by block coordinate descent \citep{yuan2006model}, while a closed-form block update is available only under the orthogonality condition $\bX_g^\top\bX_g=\bI$ \citep{meier2008group,friedman2010note}.

To construct our proposed group adaptive variable selector (GAVS), we adopt a one-step block update initialized at the posterior mean, paralleling the one-step approximation underlying SAVS in Section~\ref{review.SAVS}. To derive the GAVS procedure, consider the objective in \eqref{GAVS.optim} and fix the current iterate at $\bbeta^{(k)}$. Holding all groups other than $g$ fixed, the blockwise objective for $\bbeta_g$ is
\[
Q_g(\bbeta_g)
=
\frac{1}{2}\bigl\|
\bX\hat{\bbeta}
-
\bX_{-g}\bbeta_{-g}^{(k)}
-
\bX_g\bbeta_g
\bigr\|^2
+
\sum_{h\ne g}\mu_h\|\bbeta_h^{(k)}\|
+
\mu_g\|\bbeta_g\|,
\]
where $\bX_{-g}$ and $\bbeta_{-g}$ denote the design matrix and coefficient vector after excluding group $g$. To obtain the one-step approximation underlying GAVS, we initialize the coordinate descent algorithm at the posterior mean, $\bbeta^{(0)}=\hat{\bbeta}$. Under this initialization, $\bX\hat{\bbeta}-\bX_{-g}\hat{\bbeta}_{-g}=\bX_g\hat{\bbeta}_g$, so the first block update reduces to
\begin{equation}
\label{suboptim.GAVS}
\bbeta_g^{(1)}
=
\arg\min_{\bdb}
\left\{
\frac{1}{2}\|\bX_g\hat{\bbeta}_g-\bX_g\bdb\|^2
+
\mu_g\|\bdb\|
\right\},
\end{equation}
where $\bdb\in\mathbb{R}^{s_g}$ denotes a candidate coefficient vector for group $g$, and $s_g$ is the size of group $g$. Thus, GAVS can be viewed as a one-step blockwise
approximation, whereby each group is updated independently
while holding the remaining groups fixed at their posterior
means, directly paralleling the construction of SAVS. The subgradient optimality condition for \eqref{suboptim.GAVS} implies that $\bbeta_g^{(1)}=\mathbf{0}$ if and only if $\|\bX_g^\top\bX_g\hat{\bbeta}_g\|\leq\mu_g$. Accordingly, the one-step grouped sparse estimator is
\[
\hat{\bbeta}_g^{\,GAVS}
=
\begin{cases}
\mathbf{0},
& \text{if } \|\bX_g^\top\bX_g\hat{\bbeta}_g\|\leq\mu_g, \\[1em]
\displaystyle
\arg\min_{\bdb}
\left\{
\frac{1}{2}\|\bX_g\hat{\bbeta}_g-\bX_g\bdb\|^2
+
\mu_g\|\bdb\|
\right\},
& \text{otherwise}.
\end{cases}
\]
Hence, GAVS either removes the entire group or updates its coefficients through the corresponding group-lasso subproblem. In practice, we set $\mu_g=s_g/\|\hat{\bbeta}_g\|^2$. The factor $s_g$ adjusts for differences in group dimension, since larger groups tend to have larger Euclidean norms and would otherwise be favored by the selection rule. The term $\|\hat{\bbeta}_g\|^2$ measures the overall signal strength of the group and plays a role analogous to the coefficient-specific weighting in SAVS. Consequently, groups with stronger posterior signals receive less penalization, whereas groups with weaker signals are penalized more heavily.

Unlike SAVS in the ungrouped setting, the block subproblem in \eqref{suboptim.GAVS} generally does not admit a simple closed-form solution. This is an important distinction between grouped and coefficient-level sparsification, since the coefficients within an active group cannot be updated through an elementwise thresholding rule. We therefore follow \citet{friedman2010note} and solve the block subproblem by coordinate descent, updating the elements of $\bbeta_g$ within groups that remain active after the group-level screening step until convergence. The resulting procedure is straightforward to implement using standard numerical optimization routines.

\subsubsection{Sparse Grouped Adaptive Variable Selector}
\label{SGAVS}

\citet{simon2013sparse} note that, although the group lasso induces sparsity at the group level, all coefficients within a selected group remain nonzero. In many applications, however, sparsity is desirable both across groups and within selected groups. For example, with seasonal dummy variables, one may wish to determine not only whether seasonality is relevant overall, but also which individual seasonal effects are important. To accommodate this structure, \citet{simon2013sparse} propose the sparse group lasso, which induces both between-group and within-group sparsity, while \citet{fang2015bi} subsequently develop an adaptive extension. Motivated by these approaches, we extend GAVS to a sparse grouped adaptive variable selector (SGAVS) by augmenting the objective in \eqref{GAVS.optim}. Specifically, we define the sparse estimator as 
\begin{equation}
\label{SGAVS.optim}
    \min_{\bbeta} 
    \frac{1}{2}\|\bX\hat{\bbeta}-\bX\bbeta\|^2
    +
    \sum_{g=1}^G \mu_g\|\bbeta_g\|
    +
    \sum_{g=1}^G \sum_{j=1}^{s_g}\mu_{gj}|\beta_{gj}|,
\end{equation}
where $\mu_g$ and $\mu_{gj}$ denote adaptive group-specific and coefficient-specific penalty weights, respectively. As in GAVS, we propose $\mu_g=s_g/\|\hat{\bbeta}_g\|^2$. For within-group selection, we define $\rho_{gj}=|\hat{\beta}_{gj}|^2/\|\hat{\bbeta}_g\|^2$ and set $\mu_{gj}=\mu_g(1-\rho_{gj})$, where $\rho_{gj}$ measures the contribution of coefficient $j$ to the total squared signal strength of group $g$. Thus, coefficients that account for a larger share of the group signal receive a smaller within-group penalty.

This coefficient-specific weight is designed to make the second stage of SGAVS a group-conditioned within-group selection procedure. Under the horseshoe prior and its variants, some posterior mean coefficients may be strongly shrunk toward zero. Directly using the conventional SAVS weight $1/|\hat{\beta}_{gj}|^2$ can therefore produce excessively large coefficient-specific penalties and eliminate too many coefficients, even within a group that has already been selected. The proposed weight mitigates this problem by scaling the penalty according to the relative contribution of each coefficient to the overall group signal. Coefficients with small relative contributions receive penalties close to $\mu_g$, whereas those accounting for a larger share of the group signal are penalized less heavily. This tuning-free construction satisfies $0\leq\mu_{gj}\leq\mu_g$, avoids the potentially explosive penalties induced by the conventional SAVS weight under strong horseshoe shrinkage, and preserves the intended bi-level selection mechanism of SGAVS.

To obtain a one-step approximation initialized at the posterior mean, we follow the coordinate descent strategy of \citet{friedman2010note}. For ease of exposition, consider a single group $g$ with design matrix $\bX_g=(\bX_{g1},\ldots,\bX_{gs_g})$, where $\bX_{gj}$ denotes the column associated with coefficient $\beta_{gj}$ for $j=1,\ldots,s_g$. Starting from the posterior mean, SGAVS first determines whether group $g$ should be retained and then performs coefficient-level updates within the selected group. The resulting procedure is summarized in Algorithm~\ref{alg:SGAVS}.

\section{Simulation Study}
\label{Sec:Simulation}

In this section we evaluate the proposed selectors. We first compare GAVS and SGAVS with the original SAVS proposal of \citet{ray2018signal} in a standard linear regression setting using posterior mean estimates; see Section~\ref{Sec:Simulation in linear regression}. We then extend the evaluation to TVP models in Section~\ref{Sec:Simulation in TVP models}.

For the TVP setting, we follow \citet{huber2021inducing} and apply the proposed selectors separately to each retained MCMC draw. This draw-by-draw sparsification propagates posterior uncertainty in both the coefficients and the dynamic design matrix through the selection procedure, as discussed in Section~\ref{review.SAVS}. Although GAVS and SGAVS are computationally more demanding than SAVS, their draw-by-draw implementation remains tractable. The additional computational cost arises from the coordinate
descent updates required to solve the active-group subproblems,
namely, the optimization problems within groups retained after
group-level screening, whereas SAVS admits a closed-form
one-step update. In practice, these subproblems are typically low dimensional after group-level screening, particularly for natural groups such as lagged predictors and seasonal indicators, and each coordinate update involves only a one-dimensional optimization.

\subsection{Selectors performance in linear regression}
\label{Sec:Simulation in linear regression}

In this section, we evaluate the performance of GAVS and SGAVS in a linear regression setting with the HS, GHS and AGHS priors described in Section~\ref{sec:Bayes_MCMC}. We generate $n=200$ observations with $p=120$ predictors partitioned into $G=12$ groups of size $s_g=10$. The predictors follow a Gaussian design with zero mean and unit marginal variance, within-group correlation $0.5$, and zero correlation across groups. Gaussian errors with with zero mean and standard deviation $3$ are added to the linear predictor.

We study four sparsity configurations. The first three configurations are designed to capture different forms of group sparsity: Group~1 is fully active, Group~2 is partially active, and Group~3 is sparse but contains relevant predictors, while all remaining groups are inactive. Specifically, Configuration~1 represents a strong-signal design, with 10, 5, and 1 active coefficients of magnitude $1$ in Groups~1, 2, and 3, respectively. Configuration~2 preserves the same sparsity pattern but reduces all active coefficients to magnitude $0.3$. Configuration~3 considers mixed signals: Group~1 contains 10 active coefficients alternating between magnitudes $1$ and $0.3$, Group~2 contains 6 active coefficients following the same pattern, and Group~3 contains 2 active coefficients with magnitudes $1$ and $0.3$. Configuration~4 represents a dense active-group design: all predictors in the first three groups are active, with coefficients of magnitude $1$ in Group~1, $0.3$ in Group~2, and alternating magnitudes $1$ and $0.3$ in Group~3. The remaining groups are inactive in all configurations.

Forecasting performance is evaluated using the first $150$ observations as the training sample and the remaining $50$ observations as the test sample. Variable and group selection performance is evaluated by the $F_1$-score \citep{van2004geometry}. Let TP, FP, and FN denote the numbers of true positives, false positives, and false negatives, respectively. Precision and recall are defined as $\mathrm{precision}=\mathrm{TP}/(\mathrm{TP}+\mathrm{FP})$ and $\mathrm{recall}=\mathrm{TP}/(\mathrm{TP}+\mathrm{FN})$, and the $F_1$-score is
\begin{equation}
\label{eq:F1score}
    F_1=\frac{2\,\mathrm{precision}\times\mathrm{recall}}
{\mathrm{precision}+\mathrm{recall}}.
\end{equation}
The $F_1$-score ranges from $0$ to $1$, with larger values indicating more accurate selection. Group selection is assessed analogously by treating each group as the selection unit. Estimation accuracy is assessed using the mean absolute error (MAE). Predictive accuracy summarized by the root mean squared error (RMSE). 
We also compare two choices of the coefficient-specific adaptive penalty. SGAVS 1 uses the weight proposed in Section~\ref{SGAVS}, whereas SGAVS 2 uses the conventional SAVS-type weight. Each simulation setting is replicated $200$ times. For each replication, five MCMC chains are initialized independently and run in \texttt{R} for $20{,}000$ iterations, with the first $5{,}000$ discarded as burn-in and every fifteenth post-burn-in draw retained. This yields $1{,}000$ retained draws per chain and $5{,}000$ posterior draws in total. 

Table~1 shows that coefficient-level selection depends on both signal strength and the degree of within-group sparsity. In the strong-signal Configuration~1, SGAVS~2 attains the highest average $F_1$ score under each prior, reaching $0.924$ under AGHS, while SAVS with AGHS is also competitive at $0.914$. GAVS performs less well in this setting because retaining an active group also preserves its irrelevant coefficients. The ranking changes in the weak-signal Configuration~2, where GAVS achieves the highest coefficient-level $F_1$ score under all three priors, indicating that pooling information at the group level can help retain signals that are difficult to identify individually. SGAVS~1 with GHS remains competitive, with an $F_1$ score of $0.778$ compared with $0.788$ for GAVS. In Configurations~3 and~4, SGAVS~1 performs best within each prior, reflecting the advantage of combining group information with within-group sparsification when signal strengths are heterogeneous or active groups are dense. Its improvement over SGAVS~2 in Configurations~2--4 supports the proposed group-conditioned penalty, although the stronger performance of SGAVS~2 in Configuration~1 indicates that neither penalty dominates uniformly.

Table~2 shows that the ranking can differ when performance is evaluated at the group level. In Configuration~1, GAVS achieves the highest group $F_1$ score under GHS and AGHS, at $0.912$ and $0.916$, respectively, despite its weaker coefficient-level performance. This difference illustrates that a method can recover the relevant groups accurately while retaining unnecessary coefficients within those groups. GAVS also performs best in the weak-signal Configuration~2 under every prior. In Configurations~3 and~4, both SGAVS variants achieve strong group recovery, with SGAVS~1 attaining the highest group $F_1$ score under every prior in Configuration~4. The differences between SGAVS~1 and SGAVS~2 are substantially smaller at the group level than at the coefficient level. For example, under AGHS in Configuration~4, SGAVS~1 increases the coefficient-level $F_1$ score from $0.852$ to $0.963$ relative to SGAVS~2, whereas the corresponding group $F_1$ score changes only from $0.970$ to $0.971$. Thus, the main advantage of SGAVS~1 over SGAVS~2 in this setting lies in improving selection within relevant groups rather than in identifying the groups themselves. 

The comparison across priors in Tables~1 and~2 further shows that incorporating group information at the shrinkage stage can improve both coefficient-level and group-level selection. GHS and AGHS generally outperform HS, indicating that prior grouping complements the group information used by the sparsification procedures. For example, in Configuration~4, the coefficient-level $F_1$ score of SGAVS~1 increases from $0.920$ under HS to $0.972$ under GHS and $0.963$ under AGHS, while the corresponding group $F_1$ score increases from $0.851$ to $0.979$ and $0.971$. Neither grouped prior dominates uniformly, suggesting that the relative value of a common group-specific scale and additional coefficient-specific adaptation depends on the underlying signal structure.

Tables~3 and~4 show that these selection gains are accompanied by improvements in estimation and forecasting. For every selector and configuration, GHS and AGHS yield lower average MAE and RMSE than HS, with GHS generally providing the strongest estimation and predictive performance. In Configuration~4, for example, the MAE of SGAVS~1 decreases from $0.087$ under HS to $0.056$ under GHS and $0.070$ under AGHS, while the corresponding RMSE decreases from $3.565$ to $3.305$ and $3.419$. Across selectors, GAVS attains the lowest RMSE within each prior and configuration, suggesting that retaining jointly informative covariates can benefit prediction even when coefficient-level sparsity is imperfect. SGAVS~1 nevertheless remains competitive in estimation and consistently achieves lower RMSE than SGAVS~2 in matched comparisons. Taken together, the results support SGAVS~1 with AGHS as a stable and flexible specification that balances group recovery, within-group sparsity, estimation, and forecasting, while SGAVS~1 with GHS is particularly attractive when estimation and predictive accuracy are the primary objectives.

\begin{table}[H]
\centering
\caption{F1 scores over replications in linear regression. Each entry reports the mean, with the standard deviation shown in parentheses below; boldface indicates methods whose performance is within around 1\% of the best-performing method in each configuration.}
\label{tab:F1 score}
\scriptsize
\setlength{\tabcolsep}{4.2pt}
\renewcommand{\arraystretch}{1.05}

\begin{threeparttable}
\resizebox{\textwidth}{!}{%
\begin{tabular}{l*{12}{c}}
\toprule
& \multicolumn{3}{c}{Configuration 1}
& \multicolumn{3}{c}{Configuration 2}
& \multicolumn{3}{c}{Configuration 3}
& \multicolumn{3}{c}{Configuration 4} \\
\cmidrule(lr){2-4}
\cmidrule(lr){5-7}
\cmidrule(lr){8-10}
\cmidrule(lr){11-13}
& HS & GHS & AGHS
& HS & GHS & AGHS
& HS & GHS & AGHS
& HS & GHS & AGHS \\
\midrule

SAVS
& 0.793 & 0.857 & \textbf{0.914}
& 0.443 & 0.668 & 0.528
& 0.675 & 0.795 & 0.779
& 0.722 & 0.898 & 0.839 \\
& (0.072) & (0.055) & \textbf{(0.046)}
& (0.120) & (0.096) & (0.119)
& (0.075) & (0.066) & (0.069)
& (0.057) & (0.041) & (0.045) \\

\addlinespace

GAVS
& 0.490 & 0.685 & 0.682
& 0.757 & \textbf{0.788} & \textbf{0.788}
& 0.613 & 0.714 & 0.712
& 0.676 & 0.949 & 0.950 \\
& (0.113) & (0.087) & (0.089)
& (0.106) & \textbf{(0.084)} & \textbf{(0.083)}
& (0.112) & (0.076) & (0.075)
& (0.129) & (0.081) & (0.084) \\

\addlinespace

SGAVS 1
& 0.798 & 0.809 & 0.835
& 0.702 & 0.778 & 0.747
& 0.830 & 0.818 & \textbf{0.842}
& 0.920 & \textbf{0.972} & \textbf{0.963} \\
& (0.066) & (0.049) & (0.037)
& (0.104) & (0.073) & (0.086)
& (0.051) & (0.047) & \textbf{(0.043)}
& (0.057) & \textbf{(0.033)} & \textbf{(0.029)} \\

\addlinespace

SGAVS 2
& 0.879 & 0.864 & \textbf{0.924}
& 0.455 & 0.673 & 0.530
& 0.725 & 0.806 & 0.790
& 0.784 & 0.908 & 0.852 \\
& (0.065) & (0.050) & \textbf{(0.042)}
& (0.127) & (0.098) & (0.124)
& (0.074) & (0.063) & (0.071)
& (0.057) & (0.037) & (0.041) \\

\bottomrule
\end{tabular}%
}
\end{threeparttable}
\end{table}

\begin{table}[H]
\centering
\caption{Group F1 scores over replications in linear regression. Each entry reports the mean, with the standard deviation shown in parentheses below; boldface indicates methods whose performance is within around 1\% of the best-performing method in each configuration.}
\label{tab:group F1 score}
\scriptsize
\setlength{\tabcolsep}{4.2pt}
\renewcommand{\arraystretch}{1.05}

\begin{threeparttable}
\resizebox{\textwidth}{!}{%
\begin{tabular}{l*{12}{c}}
\toprule
& \multicolumn{3}{c}{Configuration 1}
& \multicolumn{3}{c}{Configuration 2}
& \multicolumn{3}{c}{Configuration 3}
& \multicolumn{3}{c}{Configuration 4} \\
\cmidrule(lr){2-4}
\cmidrule(lr){5-7}
\cmidrule(lr){8-10}
\cmidrule(lr){11-13}
& HS & GHS & AGHS
& HS & GHS & AGHS
& HS & GHS & AGHS
& HS & GHS & AGHS \\
\midrule

SAVS
& 0.611 & 0.885 & 0.885
& 0.699 & 0.723 & 0.737
& 0.714 & 0.908 & 0.897
& 0.551 & 0.918 & 0.879 \\
& (0.120) & (0.121) & (0.119)
& (0.150) & (0.134) & (0.126)
& (0.148) & (0.113) & (0.110)
& (0.091) & (0.100) & (0.115) \\

\addlinespace

GAVS
& 0.735 & \textbf{0.912} & \textbf{0.916}
& 0.749 & \textbf{0.760} & \textbf{0.760}
& 0.832 & 0.938 & 0.939
& 0.676 & 0.949 & 0.950 \\
& (0.133) & \textbf{(0.112)} & \textbf{(0.108)}
& (0.115) & \textbf{(0.107)} & \textbf{(0.111)}
& (0.126) & (0.096) & (0.090)
& (0.129) & (0.081) & (0.084) \\

\addlinespace

SGAVS 1
& 0.865 & 0.898 & \textbf{0.913}
& 0.713 & 0.708 & 0.714
& 0.917 & \textbf{0.943} & \textbf{0.950}
& 0.851 & \textbf{0.979} & \textbf{0.971} \\
& (0.131) & (0.106) & \textbf{(0.106)}
& (0.138) & (0.142) & (0.137)
& (0.107) & \textbf{(0.092)} & \textbf{(0.091)}
& (0.126) & \textbf{(0.052)} & \textbf{(0.061)} \\

\addlinespace

SGAVS 2
& 0.855 & 0.901 & \textbf{0.913}
& 0.730 & 0.729 & 0.731
& 0.907 & \textbf{0.950} & \textbf{0.949}
& 0.818 & \textbf{0.975} & \textbf{0.970} \\
& (0.136) & (0.111) & \textbf{(0.107)}
& (0.131) & (0.131) & (0.125)
& (0.109) & \textbf{(0.089)} & \textbf{(0.092)}
& (0.128) & \textbf{(0.057)} & \textbf{(0.062)} \\

\bottomrule
\end{tabular}%
}
\end{threeparttable}
\end{table}

\begin{table}[H]
\centering
\caption{MAE over replications in linear regression. Each entry reports the mean, with the standard deviation shown in parentheses below; boldface indicates methods whose performance is within around 1\% of the best-performing method in each configuration.}
\label{tab:MAE}
\scriptsize
\setlength{\tabcolsep}{4.2pt}
\renewcommand{\arraystretch}{1.05}

\begin{threeparttable}
\resizebox{\textwidth}{!}{%
\begin{tabular}{l*{12}{c}}
\toprule
& \multicolumn{3}{c}{Configuration 1}
& \multicolumn{3}{c}{Configuration 2}
& \multicolumn{3}{c}{Configuration 3}
& \multicolumn{3}{c}{Configuration 4} \\
\cmidrule(lr){2-4}
\cmidrule(lr){5-7}
\cmidrule(lr){8-10}
\cmidrule(lr){11-13}
& HS & GHS & AGHS
& HS & GHS & AGHS
& HS & GHS & AGHS
& HS & GHS & AGHS \\
\midrule

SAVS
& 0.073 & \textbf{0.048} & 0.053
& 0.042 & 0.031 & 0.039
& 0.064 & 0.050 & 0.053
& 0.103 & 0.061 & 0.078 \\
& (0.014) & \textbf{(0.009)} & (0.010)
& (0.006) & (0.005) & (0.005)
& (0.011) & (0.008) & (0.009)
& (0.015) & (0.009) & (0.010) \\

\addlinespace

GAVS
& 0.074 & 0.054 & 0.057
& 0.035 & \textbf{0.027} & 0.032
& 0.061 & 0.054 & 0.053
& 0.089 & \textbf{0.055} & 0.068 \\
& (0.013) & (0.009) & (0.010)
& (0.006) & \textbf{(0.006)} & (0.005)
& (0.011) & (0.009) & (0.009)
& (0.015) & \textbf{(0.009)} & (0.010) \\

\addlinespace

SGAVS 1
& 0.067 & 0.051 & 0.054
& 0.038 & 0.029 & 0.034
& 0.057 & 0.050 & 0.050
& 0.087 & \textbf{0.056} & 0.070 \\
& (0.012) & (0.008) & (0.009)
& (0.006) & (0.005) & (0.005)
& (0.010) & (0.008) & (0.009)
& (0.013) & \textbf{(0.008)} & (0.009) \\

\addlinespace

SGAVS 2
& 0.067 & \textbf{0.048} & 0.052
& 0.040 & 0.031 & 0.037
& 0.060 & \textbf{0.049} & 0.052
& 0.095 & 0.060 & 0.076 \\
& (0.013) & \textbf{(0.009)} & (0.010)
& (0.005) & (0.005) & (0.005)
& (0.010) & \textbf{(0.008)} & (0.009)
& (0.014) & (0.008) & (0.010) \\

\bottomrule
\end{tabular}%
}
\end{threeparttable}
\end{table}

\begin{table}[H]
\centering
\caption{RMSE over replications in linear regression. Each entry reports the mean, with the standard deviation shown in parentheses below; boldface indicates methods whose performance is within around 1\% of the best-performing method in each configuration.}
\label{tab:RMSE}
\scriptsize
\setlength{\tabcolsep}{4.2pt}
\renewcommand{\arraystretch}{1.05}

\begin{threeparttable}
\resizebox{\textwidth}{!}{%
\begin{tabular}{l*{12}{c}}
\toprule
& \multicolumn{3}{c}{Configuration 1}
& \multicolumn{3}{c}{Configuration 2}
& \multicolumn{3}{c}{Configuration 3}
& \multicolumn{3}{c}{Configuration 4} \\
\cmidrule(lr){2-4}
\cmidrule(lr){5-7}
\cmidrule(lr){8-10}
\cmidrule(lr){11-13}
& HS & GHS & AGHS
& HS & GHS & AGHS
& HS & GHS & AGHS
& HS & GHS & AGHS \\
\midrule

SAVS
& 3.540 & \textbf{3.302} & 3.353
& 3.364 & 3.268 & 3.319
& 3.498 & 3.323 & 3.376
& 3.730 & 3.344 & 3.514 \\
& (0.384) & \textbf{(0.337)} & (0.354)
& (0.356) & (0.344) & (0.351)
& (0.397) & (0.348) & (0.374)
& (0.394) & (0.351) & (0.378) \\

\addlinespace

GAVS
& 3.439 & \textbf{3.282} & 3.317
& 3.200 & \textbf{3.136} & 3.170
& 3.346 & \textbf{3.266} & \textbf{3.278}
& 3.498 & \textbf{3.243} & 3.350 \\
& (0.371) & \textbf{(0.336)} & (0.349)
& (0.332) & \textbf{(0.319)} & (0.327)
& (0.371) & \textbf{(0.337)} & \textbf{(0.352)}
& (0.359) & \textbf{(0.327)} & (0.340) \\

\addlinespace

SGAVS 1
& 3.459 & \textbf{3.305} & 3.331
& 3.336 & 3.267 & 3.291
& 3.395 & 3.315 & 3.318
& 3.565 & 3.305 & 3.419 \\
& (0.374) & \textbf{(0.337)} & (0.352)
& (0.351) & (0.345) & (0.345)
& (0.378) & (0.345) & (0.360)
& (0.373) & (0.344) & (0.355) \\

\addlinespace

SGAVS 2
& 3.528 & 3.315 & 3.363
& 3.383 & 3.293 & 3.340
& 3.501 & 3.342 & 3.392
& 3.708 & 3.358 & 3.521 \\
& (0.387) & (0.338) & (0.356)
& (0.358) & (0.349) & (0.354)
& (0.400) & (0.351) & (0.379)
& (0.398) & (0.357) & (0.378) \\

\bottomrule
\end{tabular}%
}
\end{threeparttable}
\end{table}

\subsection{Simulations of TVP models}
\label{Sec:Simulation in TVP models}

For the TVP setting, the simulation design parallels the four configurations considered in Section~\ref{Sec:Simulation in linear regression} and is implemented under the three variants of the horseshoe prior. The main difference is that the selection now concerns both static coefficients and process-variance components. A covariate is treated as active if either its static coefficient or its process variance is nonzero. In Configurations~1--3, Group~1 is fully active, Group~2 is partially active, and Group~3 is sparse but contains at least one active covariate. All remaining groups are inactive, with both the corresponding static coefficients and process variances set to zero. We consider $T=300$ with $p=60$ covariates in $G=6$ groups each of size $s_g=10$. 

Configuration~1 represents a strong static and time-varying signal design. Group~1 contains 10 active covariates with static coefficient magnitude $1$ and process standard deviation $\sqrt{\theta_j}=0.13$, Group~2 contains 6 active covariates with the same signal magnitudes, and Group~3 contains one such covariate. Configuration~2 preserves the same sparsity pattern but reduces the signal magnitudes to $0.3$ for the static coefficients and $\sqrt{\theta_j}=0.06$ for the process standard deviations. Configuration~3 considers mixed signals: in Group~1, the active covariates alternate between static coefficient magnitudes $1$ and $0.3$ and between process standard deviations $0.13$ and $0.06$, Group~2 contains 6 active covariates following the same alternating pattern, while Group~3 contains 2 active covariates with static coefficient magnitudes $1$ and $0.3$ and process standard deviations $0.13$ and $0.06$, respectively. Configuration~4 corresponds to the dense active-group design considered in the linear-regression simulation. All covariates in the first three groups are active. Group~1 contains strong signals, with static coefficient magnitude $1$ and process standard deviation $0.13$, Group~2 contains weak signals, with static coefficient magnitude $0.3$ and process standard deviation $0.06$, and Group~3 contains mixed signals, with static coefficient magnitudes alternating between $1$ and $0.3$ and process standard deviations alternating between $0.13$ and $0.06$. The remaining groups are inactive.

The data are generated from the TVP model $y_t=\bx_t^\top\bbeta_t+\epsilon_t$, with $\epsilon_t\sim N(0,\sigma^2)$ for $t=1,\ldots,T$. We set $\sigma=1$. The coefficient process is represented in non-centered form as $\bbeta_t=\bbeta+\operatorname{diag}(\sqrt{\theta_1},\ldots,\sqrt{\theta_p})\widetilde{\bbeta}_t$, where $\widetilde{\bbeta}_t=\widetilde{\bbeta}_{t-1}+\bw_t$ and $\bw_t\sim N(\mathbf{0},\bI_p)$. Under this parameterization, $\beta_j$ represents the static effect of covariate $j$, while $\theta_j$ governs the magnitude of its time variation. The covariates are generated from a block-correlated Gaussian design with zero mean and unit marginal variance, within-group correlation $0.5$, and zero correlation across groups. All covariates are standardized before estimation.

To assess selection accuracy, \citet{huber2021inducing} report the average hit rate, defined as the percentage of zero components correctly estimated as zero. In sparse designs, however, this measure can be dominated by true negatives, so a method may attain a high hit rate despite limited ability to recover active static coefficients or process-variance components. We therefore report average $F_1$ scores and grouped $F_1$ scores. For each retained MCMC draw, the $F_1$ score is computed as in \eqref{eq:F1score}, and the grouped $F_1$ score is defined analogously by treating each group as the selection unit. Reported draw-specific scores are then averaged over the retained MCMC draws. Selection of static coefficients is referred to as static-coefficient selection, whereas selection of process-variance components is referred to as variance selection. We additionally report $F_1$ scores based on applying each selector to the posterior means of the static coefficients and process-variance components, together with the corresponding group-level $F_1$ scores.

To assess estimation accuracy, we apply each sparsifying selector to every retained MCMC draw, average the resulting sparse estimates across draws, and report the MAE. For forecasting, the final 50 observations are reserved as the test sample. Predictions are averaged over the retained MCMC draws, and forecasting accuracy is summarized by the RMSE. We perform 100 replications, for each of which the MCMC sampler is run for 20,000 iterations, with the first 10,000 discarded as burn-in, yielding 10,000 posterior draws. Given the well-known mixing difficulties of MCMC samplers for TVP models, we retain all post-burn-in draws without thinning to preserve as much Monte Carlo information as possible.

Table~\ref{tab:F1 score.static coefficient, T=300} shows average $F_1$ scores for static-coefficient selection. SGAVS~1 attains the highest average $F_1$ score within each prior in Configurations~3 and~4, indicating particularly strong performance when signal strengths are heterogeneous or active groups are relatively dense. It also performs well in Configuration~1, although SGAVS~2 has a slight advantage under GHS. In contrast, GAVS yields the highest $F_1$ score in the weak-signal Configuration~2 under all three priors, while SAVS and SGAVS~2 perform less favorably in this setting. The grouped priors, GHS and AGHS, generally improve static-coefficient selection relative to HS, although neither uniformly dominates across configurations.

Table~\ref{tab:F1 score.variance, T=300} shows that variance-selection performance depends on both within-group sparsity and sample size. GAVS performs particularly well in Configuration~4, where the active groups are dense. SGAVS~1 attains the highest $F_1$ score in Configuration~3 under all three priors and in Configuration~2 under GHS and AGHS, whereas SAVS and SGAVS~2 are particularly competitive in the strong-signal Configuration~1.



Table~\ref{tab:group F1 score.T=300} provides a complementary assessment at the group level. Both SGAVS variants achieve accurate group recovery, particularly under GHS and AGHS. For SGAVS~1 with AGHS, the average group-level $F_1$ score ranges from 0.868 to 0.970. Differences between SGAVS~1 and SGAVS~2 are generally modest at the group level, even when their component-level performance differs more substantially. This pattern indicates that accurate recovery of the active-group structure does not necessarily imply equally accurate identification of the individual static coefficients and process-variance components within those groups.

Table~\ref{tab:MAE.T=300} indicates that estimation accuracy varies more across priors than across selectors. GHS generally yields the lowest MAE, although AGHS performs best in Configuration~3 at $T=500$. The forecasting results in Table~\ref{tab:RMSE.T=300} are more uniform, with GAVS attaining the lowest RMSE for every prior--configuration combination. SGAVS~1 nevertheless remains competitive and yields a lower RMSE than SGAVS~2 in every matched comparison. Together with its strong performance in static-coefficient and group selection, these results suggest that SGAVS~1 combined with AGHS provides relatively stable performance across the criteria considered and is broadly consistent with the patterns observed in the linear-regression setting.

The selection results based on posterior means for $T=300$ are reported in Appendix~\ref{appendix:T300sims}. To investigate the effect of sample size, we conduct additional simulations with $T=500$, with the results reported in Appendix~\ref{appendix:T500sims}. These results show that increasing the sample size from $T=300$ to $T=500$ generally improves variance and group selection, whereas the gains in static-coefficient selection are less consistent. Group-level F1 scores increase across all matched comparisons, and both SAVS and SGAVS 2 exhibit improved variance selection under every prior and simulation configuration. In contrast, static-coefficient selection does not improve uniformly, with declines observed across all combinations of selection methods and priors in the weak-signal configuration. Improvements in estimation MAE are generally modest, while forecasting RMSE exhibits no systematic reduction. These results suggest that longer time series provide more consistent gains in identifying process-variance and group sparsity than in recovering static coefficients under the scenarios considered.

\begin{table}[H]
\centering
\caption{Average F1 scores for static-coefficient selection in the TVP model. Each entry reports the mean, with the standard deviation shown in parentheses below; boldface indicates methods whose performance is within around 1\% of the best-performing method in each configuration.}
\label{tab:F1 score.static coefficient, T=300}
\scriptsize
\setlength{\tabcolsep}{4.2pt}
\renewcommand{\arraystretch}{1.05}

\begin{threeparttable}
\resizebox{\textwidth}{!}{%
\begin{tabular}{l*{12}{c}}
\toprule
& \multicolumn{3}{c}{Configuration 1}
& \multicolumn{3}{c}{Configuration 2}
& \multicolumn{3}{c}{Configuration 3}
& \multicolumn{3}{c}{Configuration 4} \\
\cmidrule(lr){2-4}
\cmidrule(lr){5-7}
\cmidrule(lr){8-10}
\cmidrule(lr){11-13}
& HS & GHS & AGHS
& HS & GHS & AGHS
& HS & GHS & AGHS
& HS & GHS & AGHS \\
\midrule

SAVS
& 0.583  & 0.784 & 0.751
& 0.379 & 0.589 & 0.470
& 0.523 & 0.744 & 0.655
& 0.626 & 0.853 & 0.738 \\
& (0.053) & (0.024) & (0.040)
& (0.095) & (0.129) & (0.116)
& (0.070) & (0.042) & (0.064)
& (0.047) & (0.035) & (0.048)  \\

\addlinespace

GAVS
& 0.578  & 0.726 & 0.726
& 0.715 & 0.712 & \textbf{0.741}
& 0.649 & 0.746 & 0.746
& 0.736 & 0.905 & 0.904 \\
& (0.047) & (0.033) & (0.041)
& (0.053) & (0.107) & \textbf{(0.071)}
& (0.045) & (0.035) & (0.037)
& (0.025) & (0.028) & (0.028) \\

\addlinespace

SGAVS 1
& 0.749  & \textbf{0.803} & \textbf{0.811}
& 0.529 & 0.686 & 0.623
& 0.740 & \textbf{0.798} & \textbf{0.792}
& 0.853 & \textbf{0.946} & 0.922 \\
& (0.032) & \textbf{(0.019)} & \textbf{(0.020)}
& (0.134) & (0.144) & (0.138)
& (0.063) & \textbf{(0.037)} & \textbf{(0.046)}
& (0.022) & \textbf{(0.033)} & (0.036) \\

\addlinespace

SGAVS 2
& 0.626  & \textbf{0.805} & 0.774
& 0.388 & 0.593 & 0.473
& 0.553 & 0.759 & 0.670
& 0.647 & 0.867 & 0.753 \\
& (0.057) & \textbf{(0.025)} & (0.042)
& (0.109) & (0.135) & (0.124)
& (0.079) & (0.045) & (0.068)
& (0.048) & (0.036) & (0.050) \\

\bottomrule
\end{tabular}%
}
\end{threeparttable}
\end{table}

\begin{table}[H]
\centering
\caption{Average F1 scores for variance selection in the TVP model. Each entry reports the mean, with the standard deviation shown in parentheses below; boldface indicates methods whose performance is within around 1\% of the best-performing method in each configuration.}
\label{tab:F1 score.variance, T=300}
\scriptsize
\setlength{\tabcolsep}{4.2pt}
\renewcommand{\arraystretch}{1.05}

\begin{threeparttable}
\resizebox{\textwidth}{!}{%
\begin{tabular}{l*{12}{c}}
\toprule
& \multicolumn{3}{c}{Configuration 1}
& \multicolumn{3}{c}{Configuration 2}
& \multicolumn{3}{c}{Configuration 3}
& \multicolumn{3}{c}{Configuration 4} \\
\cmidrule(lr){2-4}
\cmidrule(lr){5-7}
\cmidrule(lr){8-10}
\cmidrule(lr){11-13}
& HS & GHS & AGHS
& HS & GHS & AGHS
& HS & GHS & AGHS
& HS & GHS & AGHS \\
\midrule

SAVS
& 0.803  & 0.864 & \textbf{0.875}
& 0.675 & 0.766 & 0.725
& 0.738 & 0.818 & 0.795
& 0.710 & 0.851 & 0.781  \\
& (0.052) & (0.034) & \textbf{(0.044)}
& (0.108) & (0.091) & (0.105)
& (0.060) & (0.039) & (0.054)
& (0.051) & (0.037) & (0.049)  \\

\addlinespace

GAVS
& 0.655  & 0.719 & 0.715
& 0.751 & 0.771 & 0.764
& 0.719 & 0.756 & 0.754
& 0.845 & \textbf{0.985} & 0.973 \\
& (0.043) & (0.047) & (0.044)
& (0.066) & (0.071) & (0.069)
& (0.028) & (0.022) & (0.022)
& (0.034) & \textbf{(0.016)} &  (0.021)  \\

\addlinespace

SGAVS 1
& 0.835  & 0.837 & 0.865
& 0.736 & \textbf{0.809} & 0.782
& 0.813 & \textbf{0.838} & \textbf{0.842}
& 0.864 & 0.937 &  \textbf{0.901} \\
& (0.028) & (0.025) & (0.021)
& (0.120) & \textbf{(0.088)} & (0.104)
& (0.041) & \textbf{(0.024)} & \textbf{(0.032)}
& (0.040) & (0.035) & \textbf{(0.042)} \\

\addlinespace

SGAVS 2
& 0.835  & 0.865 & \textbf{0.880}
& 0.665 & 0.754 &  0.710
& 0.757 & 0.818 & 0.797
& 0.737 & 0.854 & 0.788  \\
& (0.055) & (0.033) & \textbf{(0.043)}
& (0.123) & (0.098) & (0.113)
& (0.065) & (0.039) & (0.055)
& (0.055) & (0.038) & (0.051)  \\

\bottomrule
\end{tabular}%
}
\end{threeparttable}
\end{table}

\begin{table}[H]
\centering
\caption{Average Group F1 scores over replications in the TVP model. Each entry reports the mean, with the standard deviation shown in parentheses below; boldface indicates methods whose performance is within around 1\% of the best-performing method in each configuration.}
\label{tab:group F1 score.T=300}
\scriptsize
\setlength{\tabcolsep}{4.2pt}
\renewcommand{\arraystretch}{1.05}

\begin{threeparttable}
\resizebox{\textwidth}{!}{%
\begin{tabular}{l*{12}{c}}
\toprule
& \multicolumn{3}{c}{Configuration 1}
& \multicolumn{3}{c}{Configuration 2}
& \multicolumn{3}{c}{Configuration 3}
& \multicolumn{3}{c}{Configuration 4} \\
\cmidrule(lr){2-4}
\cmidrule(lr){5-7}
\cmidrule(lr){8-10}
\cmidrule(lr){11-13}
& HS & GHS & AGHS
& HS & GHS & AGHS
& HS & GHS & AGHS
& HS & GHS & AGHS \\
\midrule

SAVS
& 0.719  & 0.889 & 0.859
& 0.809 & \textbf{0.878} & 0.874
& 0.750 & 0.915 & 0.881
& 0.679 & 0.867 & 0.816 \\
& (0.025) & (0.045) & (0.041)
& (0.050) & \textbf{(0.073)} & (0.064)
& (0.028) & (0.035) & (0.033)
& (0.007) & (0.032) & (0.029) \\

\addlinespace

GAVS
& 0.801  & 0.920 & 0.924
& 0.863 & \textbf{0.875} &\textbf{ 0.883}
& 0.852 & 0.948 & 0.950
& 0.718 & 0.912 & 0.900 \\
& (0.042) & (0.050) & (0.046)
& (0.066) & \textbf{(0.076)} & \textbf{(0.074)}
& (0.038) & (0.035) & (0.031)
& (0.022) & (0.030) &  (0.031)\\

\addlinespace

SGAVS 1
& 0.878 & \textbf{0.937} & \textbf{0.945}
& 0.862 & 0.853 & 0.868
& 0.926 & \textbf{0.968} & \textbf{0.970}
& 0.801 & \textbf{0.968} &  0.950\\
& (0.045) & \textbf{(0.065)} & \textbf{(0.053)}
& (0.074) & (0.078) & (0.077)
& (0.035) & \textbf{(0.046)} & \textbf{(0.036)}
& (0.035) & \textbf{(0.018)} & (0.024 )\\

\addlinespace

SGAVS 2
&  0.867 & \textbf{0.937} & \textbf{0.942}
& 0.862 & 0.860 & 0.868
& 0.917 & \textbf{0.967} & \textbf{0.969}
& 0.785 & 0.959 & 0.944 \\
& (0.046) & \textbf{(0.061)} & \textbf{(0.053)}
& (0.074) & (0.080) & (0.077)
& (0.036) & \textbf{(0.044)} & \textbf{(0.036)}
& (0.034) &  (0.020) & (0.026) \\

\bottomrule
\end{tabular}%
}
\end{threeparttable}
\end{table}

\begin{table}[H]
\centering
\caption{Average MAE over replications in the TVP model. Each entry reports the mean, with the standard deviation shown in parentheses below; boldface indicates methods whose performance is within around 1\% of the best-performing method in each configuration.}
\label{tab:MAE.T=300}
\scriptsize
\setlength{\tabcolsep}{4.2pt}
\renewcommand{\arraystretch}{1.05}

\begin{threeparttable}
\resizebox{\textwidth}{!}{%
\begin{tabular}{l*{12}{c}}
\toprule
& \multicolumn{3}{c}{Configuration 1}
& \multicolumn{3}{c}{Configuration 2}
& \multicolumn{3}{c}{Configuration 3}
& \multicolumn{3}{c}{Configuration 4} \\
\cmidrule(lr){2-4}
\cmidrule(lr){5-7}
\cmidrule(lr){8-10}
\cmidrule(lr){11-13}
& HS & GHS & AGHS
& HS & GHS & AGHS
& HS & GHS & AGHS
& HS & GHS & AGHS \\
\midrule

SAVS
& 0.102  & \textbf{0.073} & 0.085
& 0.041 & \textbf{0.034} & 0.038
& 0.082 & \textbf{0.066} & 0.072
& 0.131 & 0.091 & 0.113 \\
& (0.013) & \textbf{(0.011)} & (0.011)
& (0.004) & \textbf{(0.004)} & (0.004) 
& (0.010) & \textbf{(0.008)} & (0.010)
& (0.015) & (0.012) & (0.014) \\

\addlinespace

GAVS
& 0.101  & 0.074 & 0.084
& 0.039 & \textbf{0.033} & 0.036
& 0.080 & \textbf{ 0.066} & 0.071
& 0.125 & \textbf{0.088} & 0.109 \\
& (0.013) & (0.011) & (0.011)
& (0.004) & \textbf{(0.004)} & (0.004)
& (0.010) & \textbf{(0.008)} & (0.010)
& (0.015) & \textbf{(0.012)} & (0.014) \\

\addlinespace

SGAVS 1
& 0.099  & \textbf{0.072} & 0.084
& 0.039 & \textbf{0.034} & 0.037
& 0.079 & \textbf{0.065} & 0.071
& 0.125 & \textbf{0.089} & 0.110 \\
& (0.013) & \textbf{(0.011)} & (0.011)
& (0.004) & \textbf{(0.004)} & (0.004)
& (0.010) & \textbf{(0.008)} & (0.010)
& (0.015) & \textbf{(0.012)} & (0.014) \\

\addlinespace

SGAVS 2
& 0.100  & \textbf{0.072} & 0.084
& 0.040 & \textbf{0.034} & 0.037
& 0.079 & \textbf{0.065} & 0.071
& 0.128 & 0.090 & 0.112 \\
& (0.013) & \textbf{(0.011)} & (0.011)
& (0.004) & \textbf{(0.004)} & (0.004)
& (0.011) & \textbf{(0.008)} & (0.010)
& (0.015) & (0.012) & (0.014) \\

\bottomrule
\end{tabular}%
}
\end{threeparttable}
\end{table}

\begin{table}[H]
\centering
\caption{Average RMSE over replications in the TVP model. Each entry reports the mean, with the standard deviation shown in parentheses below; boldface indicates methods whose performance is within around 1\% of the best-performing method in each configuration.}
\label{tab:RMSE.T=300}
\scriptsize
\setlength{\tabcolsep}{4.2pt}
\renewcommand{\arraystretch}{1.05}

\begin{threeparttable}
\resizebox{\textwidth}{!}{%
\begin{tabular}{l*{12}{c}}
\toprule
& \multicolumn{3}{c}{Configuration 1}
& \multicolumn{3}{c}{Configuration 2}
& \multicolumn{3}{c}{Configuration 3}
& \multicolumn{3}{c}{Configuration 4} \\
\cmidrule(lr){2-4}
\cmidrule(lr){5-7}
\cmidrule(lr){8-10}
\cmidrule(lr){11-13}
& HS & GHS & AGHS
& HS & GHS & AGHS
& HS & GHS & AGHS
& HS & GHS & AGHS \\
\midrule

SAVS
& 3.462  &\textbf{ 3.386} & 3.408
& 2.231 & 2.229 & 2.203
& 3.000 & 2.923 & 2.944
& 4.001 & 3.853 &  3.909\\
& (0.751) & \textbf{(0.713)} & (0.739)
& (0.415) & (0.402) & (0.412)
& (0.623) & (0.587) & (0.613)
& (0.867) & (0.819) & (0.834) \\

\addlinespace

GAVS
& 3.425 & \textbf{3.370} & \textbf{3.388}
& 2.177 & \textbf{2.139} & \textbf{2.150}
& 2.951 & \textbf{2.902} & \textbf{2.914}
& 3.908 & \textbf{3.776} & 3.830 \\
& (0.729) & \textbf{(0.710)} & \textbf{(0.724)}
& (0.376) & \textbf{(0.372)} & \textbf{ (0.375)}
& (0.614) & \textbf{(0.582)} & \textbf{(0.603)}
& (0.850) & \textbf{(0.805)} & (0.815) \\

\addlinespace

SGAVS 1
& 3.450  & 3.401 & 3.410
& 2.310 & 2.300 & 2.275
& 2.991 & 2.949 & 2.950
& 3.946 & 3.828 & 3.869 \\
& (0.731) & (0.708) & (0.725)
& (0.416) & (0.416) & (0.408)
& (0.619) & (0.590) & (0.610)
& (0.855) & (0.816) & (0.822) \\

\addlinespace

SGAVS 2
& 3.484  & 3.415 & 3.440
& 2.354 & 2.328 & 2.326
& 3.036 & 2.962 & 2.985
& 4.012 & 3.875 & 3.929 \\
& (0.749) & (0.712) & (0.738)
& (0.434) & (0.429) & (0.431)
& (0.630) & (0.592) & (0.620)
& (0.866) & (0.824) & (0.836) \\

\bottomrule
\end{tabular}%
}
\end{threeparttable}
\end{table}

\section{Real Data Application}
\label{sec:real-data}

We fit the TVP model to real data using the AGHS prior together with the SGAVS1 selection procedure, a combination that exhibits stable performance in the simulation studies. The empirical application uses the Federal Reserve Economic Data--Quarterly Database (FRED-QD) of \citet{mccracken2020fred}, obtained from version 1.0.5 of the \texttt{BVAR} package \citep{kuschnig2021bvar} in \texttt{R} \citep{R2026}. The data contain 259 quarterly observations from quarter 1 of 1959 to quarter 3 of 2023 and are transformed using \texttt{BVAR::fred\_transform} with the recommended FRED-QD transformation codes. The response is annualized quarterly real GDP growth,
$y_t=400\Delta\log(\mathrm{GDPC1}_t)$, where
$\mathrm{GDPC1}_t$ denotes seasonally adjusted U.S. real
gross domestic product in quarter $t$, and $\Delta$
denotes the first-difference operator. After transformation and construction of four lags, the estimation period is spans from quarter 2 of 1960 to quarter 3 of 2023, yielding $T=254$ observations. For quarter $t$, the observation equation is
\[
y_t
=
\alpha_t
+
\sum_{\ell=1}^{4}\phi_{\ell,t}y_{t-\ell}
+
\bq_t^\top\bbeta_t
+
\sum_{g=1}^{6}\bx_{g,t}^\top\bbeta_{g,t}
+
\varepsilon_t,
\qquad
\varepsilon_t\sim N(0,\sigma^2),
\]
where $\bq_t$ contains indicators for quarters 2--4, with quarter 1 omitted, and $\bx_{g,t}$ contains the three transformed covariates in economic block $g$. We consider six FRED-QD blocks covering real activity, labor-market conditions, housing, demand and inventories, inflation, and financial conditions. The exact FRED mnemonics and transformations are reported in Appendix~\ref{app:Data}. Mnemonics ending in \texttt{x} denote series modified by the FRED-QD authors. The resulting design contains $p=26$ covariates, consisting of one intercept, four lags of GDP growth, three seasonal indicators, and 18 macroeconomic predictors.

The groups subject to shrinkage follow the economic structure of the design. The four autoregressive terms form one group, the three seasonal indicators form a second group, and each of the six economic blocks forms an additional group. The intercept is treated as a group to allow for potential time variation, yielding nine groups in total. Before estimation, all nonconstant regressors are centered and scaled to have unit sample standard deviation, while the response remains in annualized percentage points and the intercept is fixed at one. The MCMC sampler is run for $60{,}000$ iterations, with the first $30{,}000$ discarded as burn-in and the remaining $30{,}000$ retained for posterior inference. SGAVS1 is applied separately to each retained draw to propagate posterior uncertainty through the sparsification step. The posterior inclusion probability (PIP) is defined as the proportion of retained draws in which a given group or covariate is selected. We also apply SGAVS1 to the posterior mean to obtain a single sparse representation at both the group and covariate levels.

\begin{figure}[htbp]
    \centering
    \includegraphics[width = \textwidth]{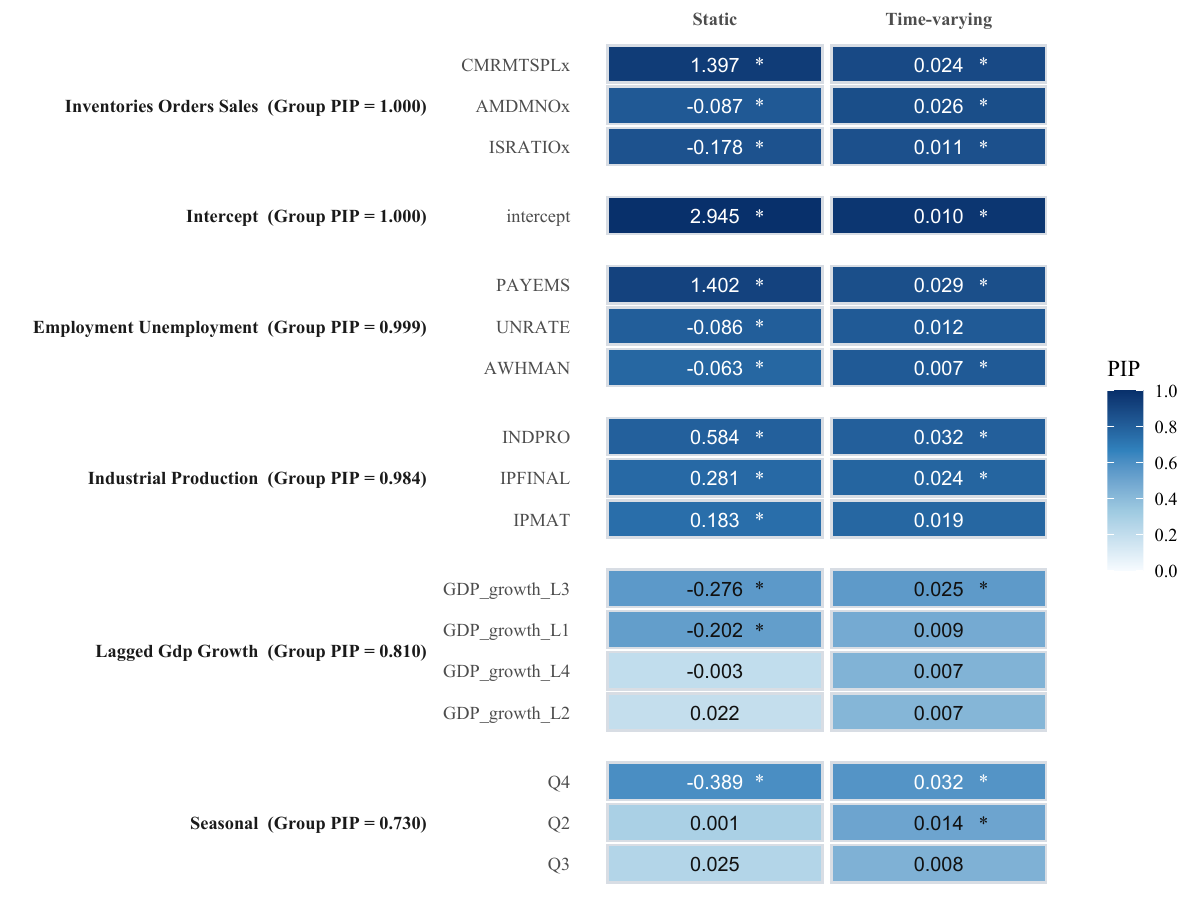}
\caption{Group and covariate PIPs for static and time-varying
effects among the groups selected by SGAVS1 in the FRED-QD
TVP model, together with the posterior means of the static
coefficients and the posterior standard deviations of the
process variances. Within each group, covariates are ordered
according to their individual PIPs. An asterisk indicates that the
corresponding covariate is selected for the static effect,
the time-varying effect, or both.}
    \label{fig:individalPIP}
\end{figure}

Figure~\ref{fig:individalPIP} shows that inventories, orders, and sales, employment and unemployment, and industrial production receive the strongest posterior support, indicating that GDP growth is closely associated with demand, labor-market conditions, and production activity. The covariate-level results further show that this support reflects both static and time-varying effects. Within the inventories, orders, and sales group, all three covariates are selected for both components. Real manufacturing and trade sales (\texttt{CMRMTSPLx}) has a relatively large positive static coefficient of $1.397$ and a state-innovation standard deviation of $0.024$, suggesting a strong average association with GDP growth together with meaningful time variation. Durable-goods orders (\texttt{AMDMNOx}) and the inventories-to-sales ratio (\texttt{ISRATIOx}) have smaller negative static coefficients of $-0.087$ and $-0.178$, respectively, while both retain time-varying components. Hence, the strong support for this group is driven by a combination of persistent effects and variation in these relationships over time.

A similar pattern emerges for the labor-market and industrial-production groups. Total nonfarm payroll employment (\texttt{PAYEMS}) has a positive static coefficient of $1.402$ and a state-innovation standard deviation of $0.029$, indicating both a strong average association with GDP growth and meaningful time variation. Within the industrial-production group, \texttt{INDPRO} and \texttt{IPFINAL} have positive static coefficients of $0.584$ and $0.281$, with corresponding state-innovation standard deviations of $0.032$ and $0.024$. These results suggest that production activity is associated with GDP growth through both persistent effects and relationships that evolve over time.

The lagged GDP-growth and seasonal groups display more selective patterns. The first and third GDP-growth lags have negative static coefficients of $-0.202$ and $-0.276$, respectively. The first lag is selected primarily through its static effect, whereas the third lag is selected for both static and time-varying components, suggesting that persistence in GDP growth is concentrated at specific horizons and is not constant over time. The seasonal group provides an even clearer example of time variation. The fourth-quarter indicator has a static coefficient of $-0.389$ and a state-innovation standard deviation of $0.032$ and is selected for both components, while the second-quarter indicator has an essentially zero static coefficient of $0.001$ but a selected time-varying component with a state-innovation standard deviation of $0.014$. This pattern indicates that some seasonal effects are relevant mainly because their influence changes over time rather than through a stable average effect. Overall, the results support the TVP specification by showing that economically relevant predictors differ both in their average effects and in the degree to which these effects evolve over time.

\section{Discussion}
\label{sec:discuss}

This paper develops a framework that incorporates group
structure into posterior shrinkage and sparsification
in TVP models. Simulations demonstrate the complementary roles of group
information in these two stages, while revealing
important differences between selection accuracy
and predictive performance. GHS generally achieves
the best estimation accuracy, whereas GAVS yields
the lowest forecasting RMSE among the selection
methods considered. SGAVS 1 performs well in identifying static coefficients when signal
strengths are heterogeneous or active groups are
dense, although its advantages are less pronounced
for variance selection. These findings indicate
that the choice of shrinkage prior and sparsification
method should account for the inferential objective
and the underlying sparsity structure. By applying
sparsification separately to each retained MCMC draw,
the proposed framework also accounts for posterior
uncertainty in the coefficients and latent states
during covariate selection. An application to U.S.
GDP growth  illustrates the practical value
of combining AGHS with SGAVS 1. The resulting
selection identifies demand, labor-market, and
production indicators as important predictors,
while distinguishing static and time-varying
effects within the selected groups.

Recently, \citet{RePEc:arx:papers:2312.10487}
proposed the dynamic triple gamma (DTG) framework
for TVP models, which allows the degree of shrinkage
on coefficient innovations to vary over time.
Specifically, the innovation distribution is
specified as
\begin{equation*}
w_{jt}\mid\theta_j,\psi_{jt}
\sim
\mathcal{N}(0,\theta_j\psi_{jt}),
\end{equation*}
where $\theta_j$ controls the overall magnitude
of time variation for predictor $j$, while
the time-dependent local scale $\psi_{jt}$
accommodates periods of stability and occasional
large coefficient changes. The DTG framework
introduces temporal dependence among the local
scales while preserving the triple-gamma marginal
shrinkage structure. Our proposed group shrinkage
priors could be incorporated into this framework
by imposing group-level shrinkage on the static
coefficients and process scales. The corresponding
sparsification procedures could then be applied
to each retained MCMC draw using the non-centered
regression representation.

A further extension would introduce group dependence
directly into the dynamic local scales. In the
original DTG hierarchy, the local scales follow
inverse-gamma distributions conditional on
coefficient-specific latent gamma processes.
To incorporate group dependence, we propose
replacing these coefficient-specific processes
with a shared latent process for each group.
Specifically, for group $g$ and predictor
$i=1,\ldots,s_g$, consider
\begin{equation}
\label{eq:group_dynamic_scale}
\psi_{gi,t}\mid c_g,L_{g,t}
\sim
\mathcal{IG}(c_g,L_{g,t}),
\end{equation}
where $L_{g,t}>0$ is a latent scale shared
by all predictors in group $g$ at time $t$,
and $c_g>0$ is the inverse-gamma shape
parameter. We further propose modeling $L_{g,t}$ using
the autoregressive gamma process of
\citet{RePEc:arx:papers:2312.10487}. The shared latent process $L_{g,t}$ induces
dependence among the local scales within each
group, allowing related predictors to share
information about their shrinkage patterns.
Meanwhile, the predictor-specific scales
$\psi_{gi,t}$ retain the flexibility to
accommodate heterogeneous coefficient changes.
Temporal dependence in $L_{g,t}$ further
allows information to be shared across
neighboring time points. This construction
provides a natural extension of the proposed
framework to grouped dynamic shrinkage.

When the number of covariates becomes sufficiently large that MCMC is impractical, variational Bayes may offer a computationally more efficient alternative \citep{loaiza2022fast} worth exploring.

\section*{Declaration of generative AI and AI-assisted technologies}

During the preparation of this work, the authors used
ChatGPT (GPT-6.2 Sol, OpenAI) to review the manuscript,
assist in checking the correctness of mathematical derivations,
and improve the clarity and presentation of the text.
After using this tool, the authors reviewed and edited
the content as necessary and take full responsibility
for the content of the published article.
\bibliographystyle{agsm}
\bibliography{paper}

@article{belmonte2014l,
  title={Hierarchical shrinkage in time-varying parameter models},
  author={Belmonte, Miguel AG and Koop, Gary and Korobilis, Dimitris},
  journal={Journal of Forecasting},
  volume={33},
  number={1},
  pages={80--94},
  year={2014},
  publisher={Wiley Online Library}
}

@article{lopes2016parsimony,
  title={Parsimony inducing priors for large scale state-space models},
  author={Lopes, Hedibert F and McCulloch, Robert E and Tsay, Ruey S},
  journal={Bayesian Analysis},
  year={2016}
}

@article{fruhwirth2010stochastic,
  title={Stochastic model specification search for {G}aussian and partial non-{G}aussian state space models},
  author={Fr{\"u}hwirth-Schnatter, Sylvia and Wagner, Helga},
  journal={Journal of Econometrics},
  volume={154},
  number={1},
  pages={85--100},
  year={2010},
  publisher={Elsevier}
}

@article{nakajima2013bayesian,
  title={Bayesian analysis of latent threshold dynamic models},
  author={Nakajima, Jouchi and West, Mike},
  journal={Journal of Business \& Economic Statistics},
  volume={31},
  number={2},
  pages={151--164},
  year={2013},
  publisher={Taylor \& Francis}
}

@article{bitto2019achieving,
  title={Achieving shrinkage in a time-varying parameter model framework},
  author={Bitto, Angela and Fr{\"u}hwirth-Schnatter, Sylvia},
  journal={Journal of Econometrics},
  volume={210},
  number={1},
  pages={75--97},
  year={2019},
  publisher={Elsevier}
}

@article{park2008bayesian,
  title={The {B}ayesian {L}asso},
  author={Park, Trevor and Casella, George},
  journal={Journal of the American Statistical Association},
  volume={103},
  pages={681--686},
  year={2008},
  publisher={American Statistical Association}
}

@article{brown2010inference,
  title={Inference with normal-gamma prior distributions in regression problems},
  author={Griffin, Jim E and Brown, Philip J},
  journal={Bayesian Analysis},
  volume={5},
  number={1},
  pages={171--188},
  year={2010}
}

@article{carvalho2010horseshoe,
  title={The horseshoe estimator for sparse signals},
  author={Carvalho, Carlos M and Polson, Nicholas G and Scott, James G},
  journal={Biometrika},
  pages={465--480},
  year={2010},
  publisher={JSTOR}
}

@inproceedings{xu2016bayesian,
  title={Bayesian grouped horseshoe regression with application to additive models},
  author={Xu, Zemei and Schmidt, Daniel F and Makalic, Enes and Qian, Guoqi and Hopper, John L},
  booktitle={Australasian Joint Conference on Artificial Intelligence},
  pages={229--240},
  year={2016},
  organization={Springer}
}

@article{he2025grouped,
  title={The Grouped Horseshoe distribution and its statistical properties},
  author={He, Virginia X and Wand, Matt P},
  journal={Stat},
  volume={14},
  number={1},
  pages={e70050},
  year={2025},
  publisher={Wiley Online Library}
}

@InProceedings{carvalho2009handling,
  title = 	 {Handling Sparsity via the Horseshoe},
  author = 	 {Carvalho, Carlos M. and Polson, Nicholas G. and Scott, James G.},
  booktitle = 	 {Proceedings of the Twelfth International Conference on Artificial Intelligence and Statistics},
  pages = 	 {73--80},
  year = 	 {2009},
  editor = 	 {van Dyk, David and Welling, Max},
  volume = 	 {5},
  series = 	 {Proceedings of Machine Learning Research},
  publisher =    {PMLR},
  url = 	 {https://proceedings.mlr.press/v5/carvalho09a.html},
}

@article{Bhattacharya02102015,
author = {Anirban Bhattacharya and Debdeep Pati and Natesh S. Pillai and David B. Dunson},
title = {Dirichlet–{L}aplace Priors for Optimal Shrinkage},
journal = {Journal of the American Statistical Association},
volume = {110},
number = {512},
pages = {1479--1490},
year = {2015},
publisher = {ASA Website},
doi = {10.1080/01621459.2014.960967},
URL = { 
    
        https://doi.org/10.1080/01621459.2014.960967
    
    

},
eprint = { 
    
        https://doi.org/10.1080/01621459.2014.960967
    
    

}

}

@article{Zhang03042022,
author = {Yan Dora Zhang and Brian P. Naughton and Howard D. Bondell and Brian J. Reich},
title = {Bayesian Regression Using a Prior on the Model Fit: The R2-D2 Shrinkage Prior},
journal = {Journal of the American Statistical Association},
volume = {117},
number = {538},
pages = {862--874},
year = {2022},
publisher = {ASA Website},
doi = {10.1080/01621459.2020.1825449},


URL = { 
    
        https://doi.org/10.1080/01621459.2020.1825449
    
    

},
eprint = { 
    
        https://doi.org/10.1080/01621459.2020.1825449
    
    

}

}

@article{eisenstat2016stochastic,
  title={Stochastic model specification search for time-varying parameter VARs},
  author={Eisenstat, Eric and Chan, Joshua CC and Strachan, Rodney W},
  journal={Econometric Reviews},
  volume={35},
  number={8-10},
  pages={1638--1665},
  year={2016},
  publisher={Taylor \& Francis}
}

@article{Jacquier01101994,
author = {Eric Jacquier and Nicholas G. Polson and Peter E. Rossi},
title = {Bayesian Analysis of Stochastic Volatility Models},
journal = {Journal of Business \& Economic Statistics},
volume = {12},
number = {4},
pages = {371--389},
year = {1994},
publisher = {ASA Website},
doi = {10.1080/07350015.1994.10524553},


URL = { 
    
    
        https://www.tandfonline.com/doi/abs/10.1080/07350015.1994.10524553
    

},
eprint = { 
    
    
        https://www.tandfonline.com/doi/pdf/10.1080/07350015.1994.10524553
    

}

}

@article{degani2022sparse,
  title={Sparse linear mixed model selection via streamlined variational Bayes},
  author={Degani, Emanuele and Maestrini, Luca and Toczyd{\l}owska, Dorota and Wand, Matt P},
  journal={Electronic Journal of Statistics},
  volume={16},
  number={2},
  pages={5182--5225},
  year={2022},
  publisher={The Institute of Mathematical Statistics and the Bernoulli Society}
}

@book{van2004geometry,
  title={The Geometry of Information Retrieval},
    author = {C. J. van Rijsbergen},
  year={2004},
  publisher={Cambridge University Press}
}

@article{hahn2015decoupling,
  title={Decoupling shrinkage and selection in Bayesian linear models: a posterior summary perspective},
  author={Hahn, P Richard and Carvalho, Carlos M},
  journal={Journal of the American Statistical Association},
  volume={110},
  number={509},
  pages={435--448},
  year={2015},
  publisher={Taylor \& Francis}
}

@article{rovckova2014emvs,
  title={EMVS: The EM approach to Bayesian variable selection},
  author={Ro{\v{c}}kov{\'a}, Veronika and George, Edward I},
  journal={Journal of the American Statistical Association},
  volume={109},
  number={506},
  pages={828--846},
  year={2014},
  publisher={Taylor \& Francis}
}

@article{huber2021inducing,
  title={Inducing sparsity and shrinkage in time-varying parameter models},
  author={Huber, Florian and Koop, Gary and Onorante, Luca},
  journal={Journal of Business \& Economic Statistics},
  volume={39},
  number={3},
  pages={669--683},
  year={2021},
  publisher={Taylor \& Francis}
}

@article{ray2018signal,
  title={Signal adaptive variable selector for the horseshoe prior},
  author={Ray, Pallavi and Bhattacharya, Anirban},
  journal={arXiv preprint arXiv:1810.09004},
  year={2018}
}

@article{zou2006adaptive,
  title={The adaptive lasso and its oracle properties},
  author={Zou, Hui},
  journal={Journal of the American statistical association},
  volume={101},
  number={476},
  pages={1418--1429},
  year={2006},
  publisher={Taylor \& Francis}
}

@article{friedman2007pathwise,
  title={Pathwise Coordinate Optimization},
  author={Friedman, Jerome and Hastie, Trevor and H{\"o}fling, Holger and Tibshirani, Robert},
  journal={The Annals of Applied Statistics},
  pages={302--332},
  year={2007},
  publisher={JSTOR}
}

@article{wang2008note,
  title={A note on adaptive group lasso},
  author={Wang, Hansheng and Leng, Chenlei},
  journal={Computational statistics \& data analysis},
  volume={52},
  number={12},
  pages={5277--5286},
  year={2008},
  publisher={Elsevier}
}

@article{meier2008group,
  title={The group lasso for logistic regression},
  author={Meier, Lukas and Van De Geer, Sara and B{\"u}hlmann, Peter},
  journal={Journal of the Royal Statistical Society Series B: Statistical Methodology},
  volume={70},
  number={1},
  pages={53--71},
  year={2008},
  publisher={Oxford University Press}
}

@article{yuan2006model,
  title={Model selection and estimation in regression with grouped variables},
  author={Yuan, Ming and Lin, Yi},
  journal={Journal of the Royal Statistical Society Series B: Statistical Methodology},
  volume={68},
  number={1},
  pages={49--67},
  year={2006},
  publisher={Oxford University Press}
}

@article{friedman2010note,
  title={A note on the group lasso and a sparse group lasso},
  author={Friedman, Jerome and Hastie, Trevor and Tibshirani, Robert},
  journal={arXiv preprint arXiv:1001.0736},
  year={2010}
}

@article{simon2013sparse,
  title={A sparse-group lasso},
  author={Simon, Noah and Friedman, Jerome and Hastie, Trevor and Tibshirani, Robert},
  journal={Journal of Computational and Graphical Statistics},
  volume={22},
  number={2},
  pages={231--245},
  year={2013},
  publisher={Taylor \& Francis}
}

@article{fang2015bi,
  title={Bi-level variable selection via adaptive sparse group Lasso},
  author={Fang, Kuangnan and Wang, Xiaoyan and Zhang, Shengwei and Zhu, Jianping and Ma, Shuangge},
  journal={Journal of Statistical Computation and Simulation},
  volume={85},
  number={13},
  pages={2750--2760},
  year={2015},
  publisher={Taylor \& Francis}
}

@article{puelz2017variable,
  title={Variable Selection in Seemingly Unrelated Regressions with Random Predictors},
  author={Puelz, David and Hahn, P Richard and Carvalho, Carlos M},
  journal={Bayesian Analysis},
  volume={12},
  number={4},
  pages={969--989},
  year={2017}
}

@article{cadonna2020triple,
  title={Triple the gamma—A unifying shrinkage prior for variance and variable selection in sparse state space and TVP models},
  author={Cadonna, Annalisa and Fr{\"u}hwirth-Schnatter, Sylvia and Knaus, Peter},
  journal={Econometrics},
  volume={8},
  number={2},
  pages={20},
  year={2020},
  publisher={MDPI}
}

@article{loaiza2022fast,
  title={Fast and accurate variational inference for models with many latent variables},
  author={Loaiza-Maya, Ruben and Smith, Michael Stanley and Nott, David J and Danaher, Peter J},
  journal={Journal of Econometrics},
  volume={230},
  number={2},
  pages={339--362},
  year={2022},
  publisher={Elsevier}
}

@techreport{mccracken2020fred,
  title={FRED-QD: A quarterly database for macroeconomic research},
  author={McCracken, Michael and Ng, Serena},
  year={2020},
  institution={National Bureau of Economic Research}
}

@article{kuschnig2021bvar,
  title={BVAR: Bayesian vector autoregressions with hierarchical prior selection in {R}},
  author={Kuschnig, Nikolas and Vashold, Lukas},
  journal={Journal of Statistical Software},
  volume={100},
  pages={1--27},
  year={2021}
}

@misc{RePEc:arx:papers:2312.10487,
      title={The Dynamic Triple Gamma Prior as a Shrinkage Process Prior for Time-Varying Parameter Models}, 
      author={Peter Knaus and Sylvia Frühwirth-Schnatter},
      year={2025},
      eprint={2312.10487},
      note={Arxiv preprint 2312.10487},
      archivePrefix={arXiv},
      primaryClass={econ.EM},
      url={https://arxiv.org/abs/2312.10487}, 
}

@Manual{R2026,
    title = {R: A Language and Environment for Statistical Computing},
    author = {{R Core Team}},
    organization = {R Foundation for Statistical Computing},
    address = {Vienna, Austria},
    year = {2026},
    doi = {10.32614/R.manuals},
    url = {https://www.R-project.org/},
  }

\newpage
\appendix

\centerline{\Large\bf Appendix for}
\vspace{0.5cm}
\centerline{\Large\bf Grouped Shrinkage and Sparsification for Time-Varying} 
\centerline{\Large\bf Parameter Models}
\ifthenelse{\boolean{UnBlinded}}{
\vskip4mm
\centerline{\normalsize\sc Yuekun Ma, Luca Maestrini and Robert G. Clark}}

\section{MCMC Algorithm}
\subsection{MCMC Algorithm for the HS--TVP Model}
\label{app:HSTVP}

\noindent\textbf{Algorithm~1.} \textit{MCMC algorithm for the horseshoe prior in TVP models.}

\begin{enumerate}
    \item Sample the latent states
    \[
    \tilde{\bbeta}=(\tilde{\bbeta}_0,\tilde{\bbeta}_1,\ldots,\tilde{\bbeta}_T),
    \qquad
    \tilde{\bbeta}_t=(\tilde{\beta}_{1t},\ldots,\tilde{\beta}_{pt})^\top,
    \qquad t=0,\ldots,T,
    \]
    conditional on the remaining parameters, following \citet{bitto2019achieving}.

    \item Jointly sample
    \[
    \bgamma=(\beta_1,\ldots,\beta_p,\sqrt{\theta_1},\ldots,\sqrt{\theta_p})^\top.
    \]
    Let
    \[
    \bz_t=(x_{t1},\ldots,x_{tp},x_{t1}\tilde{\beta}_{1t},\ldots,x_{tp}\tilde{\beta}_{pt}),
    \]
    and define
    \[
    \blambda_{\theta}=(\lambda_{\theta_1},\ldots,\lambda_{\theta_p})^\top,
    \qquad
    \blambda_{\beta}=(\lambda_{\beta_1},\ldots,\lambda_{\beta_p})^\top.
    \]
    Under the conjugate prior
    \[
    \bgamma\mid \blambda_{\theta},\blambda_{\beta}\sim\mathcal{N}(\mathbf{0},\bA_0),
    \]
    with
    \[
    \bA_0=\diag(\lambda_{\beta_1}^2,\ldots,\lambda_{\beta_p}^2,\lambda_{\theta_1}^2,\ldots,\lambda_{\theta_p}^2),
    \]
    the full conditional distribution is
    \[
    \bgamma\mid \tilde{\bbeta},\blambda_{\theta},\blambda_{\beta},\sigma^2,\by
    \sim
    \mathcal{N}(\ba_T,\bA_T),
    \]
    where
    \[
    \ba_T=\frac{1}{\sigma^2}\bA_T\bW^\top\by,
    \quad
    \bA_T=\left(\frac{1}{\sigma^2}\bW^\top\bW+\bA_0^{-1}\right)^{-1},
    \]
    where $\by=(y_1,\ldots,y_T)^\top$ and $\bW$ is the $T\times 2p$ design matrix whose $t$th row is $\bz_t$.

    \item Perform the interweaving step of \citet{bitto2019achieving}. For each $j=1,\ldots,p$:
    \begin{enumerate}
        \item transform from the non-centered parameterization to the centered parameterization through
        \[
        \bbeta_t=\bbeta+\diag(\sqrt{\theta_1},\sqrt{\theta_2},\ldots,\sqrt{\theta_p})\tilde{\bbeta}_t,
        \]
        and store the sign of $\sqrt{\theta_j}$;

        \item update $\theta_j$ and $\beta_j$ in the centered parameterization by sampling $\theta_j^{\text{new}}$ from the generalized inverse Gaussian posterior in \eqref{HS.interwave1}, and $\beta_j^{\text{new}}$ from the Gaussian posterior in \eqref{HS.interwave2};

        \item determine $\sqrt{\theta_j^{\text{new}}}$ using the same sign as the previous value of $\sqrt{\theta_j}$, and then update the non-centered state process deterministically through
        \[
        \tilde{\beta}_{jt}^{\text{new}}
        =
        \frac{\beta_{jt}-\beta_j^{\text{new}}}{\sqrt{\theta_j^{\text{new}}}},
        \qquad t=0,\ldots,T.
        \]
    \end{enumerate}
    Here,
    \begin{equation}
    \label{HS.interwave1}
    \theta_j \mid \cdot
    \sim
    \mathcal{GIG}\left(
    -\frac{T}{2},
    \frac{1}{\lambda_{\theta_j}^2},
    \sum_{t=1}^{T}(\beta_{jt}-\beta_{j,t-1})^{2}
    +(\beta_{j0}-\beta_j)^{2}
    \right),
    \end{equation}
    and
    \begin{equation}
    \label{HS.interwave2}
    \beta_j \mid \cdot
    \sim
    \mathcal{N}\left(
    \frac{\beta_{j0}\lambda_{\beta_j}^2}{\lambda_{\beta_j}^2+\theta_j},
    \frac{\lambda_{\beta_j}^2\theta_j }{\lambda_{\beta_j}^2+\theta_j}
    \right).
    \end{equation}

    \item For each $j=1,\ldots,p$, sample the local shrinkage parameters:
    \begin{equation*}
        \begin{array}{c}
  \lambda_{\theta_j}^2 \mid \xi_{\theta_j},\theta_j \sim \mathcal{GIG}(0,2\xi_{\theta_j},\theta_j),\quad \lambda_{\beta_j}^2 \mid \xi_{\beta_j},\beta_j \sim \mathcal{GIG}(0,2\xi_{\beta_j},\beta_j^2).
        \end{array}
    \end{equation*}

    \item Sample the global shrinkage parameters:
        \begin{equation*}
        \begin{array}{c}
    \tau_\theta^2 \mid \nu_\theta,\xi_{\theta_1},\ldots,\xi_{\theta_p}
    \sim
    \mathcal{G}\left(\frac{p+1}{2},\sum_{j=1}^p\xi_{\theta_j}+\nu_\theta\right),\\  \tau_\beta^2 \mid \nu_\beta,\xi_{\beta_1},\ldots,\xi_{\beta_p}
    \sim
    \mathcal{G}\left(\frac{p+1}{2},\sum_{j=1}^p\xi_{\beta_j}+\nu_\beta\right).
        \end{array}
    \end{equation*}
    
    \item Sample the auxiliary variables:
            \begin{equation*}
        \begin{array}{c}
  \xi_{\theta_j} \mid \lambda_{\theta_j},\tau_\theta \sim \mathcal{G}(1,\lambda_{\theta_j}^2+\tau_\theta^2), \quad \xi_{\beta_j} \mid \lambda_{\beta_j},\tau_\beta \sim \mathcal{G}(1,\lambda_{\beta_j}^2+\tau_\beta^2),\\
        \nu_\theta \mid \tau_\theta \sim \mathcal{G}(1,1+\tau_\theta^2),
    \quad
    \nu_\beta \mid \tau_\beta \sim \mathcal{G}(1,1+\tau_\beta^2).
        \end{array}
    \end{equation*}
   
    \item Sample
    \[
    \sigma^2 \mid \tilde{\bbeta},\bgamma,C_0,\by
    \sim
    \mathcal{IG}\left(
    c_0+\frac{T}{2},
    C_0+\frac{1}{2}\sum_{t=1}^T\left(y_t-\bz_t^\top\bgamma\right)^2
    \right),
    \]
    and then sample
    \[
    C_0 \mid \sigma^2 \sim \mathcal{G}\left(g_0+c_0,G_0+\frac{1}{\sigma^2}\right).
    \]
\end{enumerate}

\subsection{MCMC Algorithm for the AGHS--TVP Model}
\noindent\textbf{Algorithm~2.} \textit{MCMC algorithm for the adaptive grouped horseshoe prior in TVP models.}
\label{app:AGHSTVP}

\begin{enumerate}
    \item Sample the latent states
    \[
    \tilde{\bbeta}=(\tilde{\bbeta}_0,\tilde{\bbeta}_1,\ldots,\tilde{\bbeta}_T),
    \qquad
    \tilde{\bbeta}_t=(\tilde{\beta}_{1t},\ldots,\tilde{\beta}_{pt})^\top,
    \qquad t=0,\ldots,T,
    \]
    conditional on the remaining parameters. This step is identical to that in Algorithm~3.

    \item Jointly sample
    \[
    \bgamma=(\beta_1,\ldots,\beta_p,\sqrt{\theta_1},\ldots,\sqrt{\theta_p})^\top.
    \]
  Let $\bz_t=(x_{t1},\ldots,x_{tp},x_{t1}\tilde{\beta}_{1t},\ldots,x_{tp}\tilde{\beta}_{pt})$ denote the time-$t$ design vector. Let $\blambda_{\theta}=(\lambda_{\theta_1},\ldots,\lambda_{\theta_G})^\top$ and $\blambda_{\beta}=(\lambda_{\beta_1},\ldots,\lambda_{\beta_G})^\top$ denote the group-level shrinkage parameter vectors for the square roots of the process variances and the static coefficients, respectively. In addition, let
\[
    \bdelta=(\delta_{11},\ldots,\delta_{1s_1},\ldots,\delta_{G1},\ldots,\delta_{Gs_G})^\top,
    \quad
    \boldsymbol{\eta}=(\eta_{11},\ldots,\eta_{1s_1},\ldots,\eta_{G1},\ldots,\eta_{Gs_G})^\top
\]
denote the coefficient-specific within-group shrinkage parameter vectors for the process-variance and static-coefficient layers, respectively. Under the conjugate prior
    \[
    \bgamma \mid \blambda_{\theta},\blambda_{\beta},\bdelta,\boldsymbol{\eta}
    \sim
    \mathcal{N}(\mathbf{0},\bA_0),
    \]
    with
    \begin{align*}
    \bA_0
    =
    \diag(&\lambda_{\beta_1}^2\eta_{11}^2,\ldots,\lambda_{\beta_1}^2\eta_{1s_1}^2,\ldots,
    \lambda_{\beta_G}^2\eta_{G1}^2,\ldots,\lambda_{\beta_G}^2\eta_{Gs_G}^2,\\
    &\lambda_{\theta_1}^2\delta_{11}^2,\ldots,\lambda_{\theta_1}^2\delta_{1s_1}^2,\ldots,
    \lambda_{\theta_G}^2\delta_{G1}^2,\ldots,\lambda_{\theta_G}^2\delta_{Gs_G}^2),
    \end{align*}
    the full conditional distribution is
    \[
    \bgamma \mid \tilde{\bbeta},\blambda_{\theta},\blambda_{\beta},\bdelta,\boldsymbol{\eta},\sigma^2,\by
    \sim
    \mathcal{N}(\ba_T,\bA_T),
    \]
    where
    \[
    \ba_T=\frac{1}{\sigma^2}\bA_T\bW^\top\by,
    \quad
    \bA_T=\left(\frac{1}{\sigma^2}\bW^\top\bW+\bA_0^{-1}\right)^{-1},
    \]
    where $\by=(y_1,\ldots,y_T)^\top$ and $\bW$ is the $T\times 2p$ design matrix whose $t$th row is $\bz_t$.

    \item Perform the interweaving step. For each group $g=1,\ldots,G$ and each $i=1,\ldots,s_g$:
    \begin{enumerate}
        \item transform from the non-centered parameterization to the centered parameterization through
        \[
        \beta_{gi,t}=\beta_{gi}+\sqrt{\theta_{gi}}\,\tilde{\beta}_{gi,t},
        \qquad t=0,\ldots,T,
        \]
        and store the sign of $\sqrt{\theta_{gi}}$;

        \item update $\theta_{gi}$ and $\beta_{gi}$ in the centered parameterization by sampling $\theta_{gi}^{\text{new}}$ from the generalized inverse Gaussian posterior in \eqref{inter.GIG}, and $\beta_{gi}^{\text{new}}$ from the Gaussian posterior in \eqref{inter.gau};

        \item determine $\sqrt{\theta_{gi}^{\text{new}}}$ using the same sign as the previous value of $\sqrt{\theta_{gi}}$, and update the non-centered state process deterministically through
        \[
        \tilde{\beta}_{gi,t}^{\text{new}}
        =
        \frac{\beta_{gi,t}-\beta_{gi}^{\text{new}}}{\sqrt{\theta_{gi}^{\text{new}}}},
        \qquad t=0,\ldots,T.
        \]
    \end{enumerate}
    Here,
    \begin{equation}
    \label{inter.GIG}
    \theta_{gi} \mid \cdot
    \sim
    \mathcal{GIG}\left(
    -\frac{T}{2},
    \frac{1}{\lambda_{\theta_g}^2\delta_{gi}^2},
    \sum_{t=1}^{T}\big(\beta_{gi,t}-\beta_{gi,t-1}\big)^2
    +(\beta_{gi,0}-\beta_{gi})^2
    \right),
    \end{equation}
    and
    \begin{equation}
    \label{inter.gau}
    \beta_{gi} \mid \cdot
    \sim
    \mathcal{N}\left(
    \frac{\beta_{gi,0}\lambda_{\beta_g}^2\eta_{gi}^2}
    {\lambda_{\beta_g}^2\eta_{gi}^2+\theta_{gi}},
    \frac{\lambda_{\beta_g}^2\eta_{gi}^2\theta_{gi}}
    {\lambda_{\beta_g}^2\eta_{gi}^2+\theta_{gi}}
    \right).
    \end{equation}

    \item For each group $g=1,\ldots,G$, sample the group-level local shrinkage parameters:
    \[
    \lambda_{\theta_g}^2
    \mid
    \xi_{\theta_g},\theta_{g1},\ldots,\theta_{gs_g},\delta_{g1},\ldots,\delta_{gs_g}
    \sim
    \mathcal{GIG}\left(
    \frac{1-s_g}{2},
    2\xi_{\theta_g},
    \sum_{i=1}^{s_g}\frac{\theta_{gi}}{\delta_{gi}^2}
    \right),
    \]
    \[
    \lambda_{\beta_g}^2
    \mid
    \xi_{\beta_g},\beta_{g1},\ldots,\beta_{gs_g},\eta_{g1},\ldots,\eta_{gs_g}
    \sim
    \mathcal{GIG}\left(
    \frac{1-s_g}{2},
    2\xi_{\beta_g},
    \sum_{i=1}^{s_g}\frac{\beta_{gi}^2}{\eta_{gi}^2}
    \right).
    \]

    \item For each group $g=1,\ldots,G$ and each $i=1,\ldots,s_g$, sample the within-group local shrinkage parameters:
    \begin{equation*}
        \begin{array}{c}
\delta_{gi}^2 \mid \theta_{gi},\lambda_{\theta_g},\kappa_{gi}
    \sim
    \mathcal{GIG}\left(
    0,
    2\kappa_{gi},
    \frac{\theta_{gi}}{\lambda_{\theta_g}^2}
    \right), \quad  \eta_{gi}^2 \mid \beta_{gi},\lambda_{\beta_g},\zeta_{gi}
    \sim
    \mathcal{GIG}\left(
    0,
    2\zeta_{gi},
    \frac{\beta_{gi}^2}{\lambda_{\beta_g}^2}
    \right).
        \end{array}
    \end{equation*}

    \item Sample the global shrinkage parameters:
    \[
    \tau_{\theta}^2 \mid \xi_{\theta_1},\ldots,\xi_{\theta_G},\nu_\theta
    \sim
    \mathcal{G}\left(
    \frac{1+G}{2},
    \nu_\theta+\sum_{g=1}^G\xi_{\theta_g}
    \right),
    \]
    \[
    \tau_{\beta}^2 \mid \xi_{\beta_1},\ldots,\xi_{\beta_G},\nu_\beta
    \sim
    \mathcal{G}\left(
    \frac{1+G}{2},
    \nu_\beta+\sum_{g=1}^G\xi_{\beta_g}
    \right).
    \]

    \item For each group $g=1,\ldots,G$ and each $i=1,\ldots,s_g$, sample the auxiliary variables:
    \begin{equation*}
        \begin{array}{c}
             \xi_{\theta_g} \mid \lambda_{\theta_g},\tau_\theta
    \sim
    \mathcal{G}(1,\lambda_{\theta_g}^2+\tau_\theta^2),
    \quad \xi_{\beta_g} \mid \lambda_{\beta_g},\tau_\beta
    \sim
    \mathcal{G}(1,\lambda_{\beta_g}^2+\tau_\beta^2),\\
    \nu_\theta \mid \tau_\theta \sim \mathcal{G}(1,1+\tau_\theta^2),
    \quad
    \nu_\beta \mid \tau_\beta \sim \mathcal{G}(1,1+\tau_\beta^2),\\
    \kappa_{gi}\mid \delta_{gi} \sim \mathcal{G}(1,1+\delta_{gi}^2),
    \quad
    \zeta_{gi}\mid \eta_{gi} \sim \mathcal{G}(1,1+\eta_{gi}^2),
        \end{array}
    \end{equation*}

    \item Sample
    \[
    \sigma^2 \mid \tilde{\bbeta},\bgamma,C_0,\by
    \sim
    \mathcal{IG}\left(
    c_0+\frac{T}{2},
    C_0+\frac{1}{2}\sum_{t=1}^T\left(y_t-\bz_t^\top\bgamma\right)^2
    \right),
    \]
    and then sample
    \[
    C_0 \mid \sigma^2 \sim \mathcal{G}\left(g_0+c_0,G_0+\frac{1}{\sigma^2}\right).
    \]
\end{enumerate}

\section{The SAVS and SGAVS Algorithms} 
\label{appendix:algs}

\setcounter{algorithm}{2}
\begin{algorithm}[H]
\caption{SAVS algorithm for TVP models}
\label{alg:SAVS}
\begin{algorithmic}[1]
\Require Posterior mean $\hat{\bgamma}$ and design matrix $\bZ$
\For{$j=1,\ldots,2p$}
    \State $\mu_j \gets 1/|\hat{\gamma}_j|^2$
    \If{$|\hat{\gamma}_j| \cdot \|\bZ_j\|^2 \le \mu_j$}
        \State $\hat{\gamma}_j^{*} \gets 0$
    \Else
        \State $\hat{\gamma}_j^{*} \gets \operatorname{sign}(\hat{\gamma}_j)\|\bZ_j\|^{-2}\left(|\hat{\gamma}_j| \cdot \|\bZ_j\|^2-\mu_j\right)_{+}$
    \EndIf
\EndFor
\State \textbf{Output:} A sparse estimate $\hat{\bgamma}^{*}$
\end{algorithmic}
\end{algorithm}

\begin{algorithm}[H]
\caption{SGAVS algorithm for TVP models}
\label{alg:SGAVS}
\begin{algorithmic}[4]
\Require Posterior mean $\hat{\bbeta}$, design matrix $\bX$, group-specific weights $\{\mu_g\}_{g=1}^G$, and coefficient-specific weights $\{\mu_{gj}\}$.

\State Set $\by^* \gets \bX\hat{\bbeta}$.

\For{$g=1,\ldots,G$}
    \State 
    $\displaystyle
    \bR_g^{(0)}
    \gets
    \by^*-\sum_{h\ne g}\bX_h\hat{\bbeta}_h
    =\bX_g\hat{\bbeta}_g.
    $

    \For{$j=1,\ldots,s_g$}
        \State $a_{gj}\gets\bX_{gj}^\top\bR_g^{(0)}$.
        \State
        $\displaystyle
        d_{gj}\gets
        \begin{cases}
            a_{gj}/\mu_{gj},
            & \text{if } |a_{gj}/\mu_{gj}|\leq 1,\\
            \operatorname{sign}(a_{gj}/\mu_{gj}),
            & \text{otherwise}.
        \end{cases}
        $
    \EndFor

    \State
    $\displaystyle
    J_g
    \gets
    \mu_g^{-2}
    \sum_{j=1}^{s_g}
    (a_{gj}-\mu_{gj}d_{gj})^2.
    $

    \If{$J_g\leq 1$}
        \State $\bbeta_g^{(1)}\gets\mathbf{0}$.
    \Else
        \For{$j=1,\ldots,s_g$}
            \State 
            $\displaystyle
            \br_{gj}^{(0)}
            \gets
            \bR_g^{(0)}
            -
            \sum_{\ell\ne j}
            \bX_{g\ell}\hat{\beta}_{g\ell}.
            $

            \If{$|\bX_{gj}^\top\br_{gj}^{(0)}|\leq\mu_{gj}$}
                \State $\beta_{gj}^{(1)}\gets0$.
            \Else
                \State
                $\displaystyle
                \beta_{gj}^{(1)}
                \gets
                \arg\min_{u\in\mathbb{R}}
                q_{gj}^{(0)}(u),
                $
                \Statex \hspace{\dimexpr\algorithmicindent*9/2\relax} where
                $\displaystyle
                q_{gj}^{(0)}(u)
                =
                \frac{1}{2}
                \|\br_{gj}^{(0)}-\bX_{gj}u\|_2^2
                +
                \mu_g
                \sqrt{
                    u^2+
                    \sum_{\ell\ne j}
                    \hat{\beta}_{g\ell}^{\,2}
                }
                +
                \mu_{gj}|u|.
                $
            \EndIf
        \EndFor
    \EndIf
\EndFor

\State Set $\bbeta^{SGS}\gets\bbeta^{(1)}$.
\State \Return
$\displaystyle
\bbeta^{SGS}
=
\bigl(
(\bbeta_1^{SGS})^\top,
\ldots,
(\bbeta_G^{SGS})^\top
\bigr)^\top.
$
\end{algorithmic}
\end{algorithm}

\section{Additional Results from Simulation Studies}
\label{sim:TVP model}

\subsection{Additional TVP Simulation Results for \texorpdfstring{$T=300$}{T = 300}}
\label{appendix:T300sims}

Tables~\ref{tab:F1 score.static coefficient pm.T=300}
and~\ref{tab:F1 score.variance pm, T=300} report the $F_1$
scores for static-coefficient and variance selection based
on posterior means, respectively. For static-coefficient
selection, SAVS and SGAVS~2 perform similarly across all
configurations, achieving their highest scores under AGHS
in Configuration~1. GAVS performs particularly well in
Configurations~2 and~4, achieving nearly perfect selection
under both GHS and AGHS in Configuration~4. In contrast,
SGAVS~1 achieves the highest $F_1$ score in Configuration~3
and remains competitive in Configuration~4. For variance
selection, the choice of shrinkage prior has a more pronounced
effect, particularly for SAVS and the two SGAVS procedures,
whose performance improves substantially when replacing HS
with GHS or AGHS. SGAVS~1 achieves the highest $F_1$ scores
in Configurations~1 and~3 and performs comparably to GAVS
under GHS in Configuration~2. GAVS again performs best in
Configuration~4, achieving nearly perfect variance selection
under both grouped shrinkage priors.

Table~\ref{tab:group F1 score pm.T=300} shows that group-level
$F_1$ scores are generally higher than those for individual
static-coefficient and variance selection, with smaller
differences across selection procedures. SAVS combined with
AGHS achieves the highest group-level $F_1$ scores in
Configurations~1 and~2, while all four procedures perform
well under the grouped shrinkage priors in Configuration~3.
Notably, in Configuration~4, both SGAVS procedures achieve
perfect group selection across all replications under GHS
and AGHS, despite appreciable differences in their
individual selection performance. In particular, SGAVS~1
consistently outperforms SGAVS~2 in both static-coefficient
and variance selection in this configuration. These results
highlight the distinction between identifying relevant
groups and recovering the sparsity structure within them,
demonstrating that accurate group selection does not
necessarily translate into equally accurate individual
selection.

\begin{table}[H]
\centering
\caption{F1 scores based on posterior means for static-coefficients selection in the TVP model with $T=300$. Each entry reports the mean, with the standard deviation shown in parentheses below; boldface indicates methods whose performance is within around 1\% of the best-performing method in each configuration.}
\label{tab:F1 score.static coefficient pm.T=300}
\scriptsize
\setlength{\tabcolsep}{4.2pt}
\renewcommand{\arraystretch}{1.05}

\begin{threeparttable}
\resizebox{\textwidth}{!}{%
\begin{tabular}{l*{12}{c}}
\toprule
& \multicolumn{3}{c}{Configuration 1}
& \multicolumn{3}{c}{Configuration 2}
& \multicolumn{3}{c}{Configuration 3}
& \multicolumn{3}{c}{Configuration 4} \\
\cmidrule(lr){2-4}
\cmidrule(lr){5-7}
\cmidrule(lr){8-10}
\cmidrule(lr){11-13}
& HS & GHS & AGHS
& HS & GHS & AGHS
& HS & GHS & AGHS
& HS & GHS & AGHS \\
\midrule

SAVS
&  0.823 & 0.883 & \textbf{0.900}
&  0.440 & 0.586 & 0.509
&  0.682 & 0.821 & 0.777
& 0.765  & 0.883 &  0.821\\
& (0.082) & (0.052) & \textbf{(0.056)}
& (0.139) & (0.197) & (0.162)
& (0.125) & (0.072) & (0.092)
& (0.064) & (0.058) & (0.061)\\

\addlinespace

GAVS
& 0.757  & 0.810 & 0.790
& \textbf{0.813  }& 0.783 & 0.801
& 0.783  & 0.817 & 0.794
& 0.950  & \textbf{0.996 }&  \textbf{0.996}\\
& (0.080) & (0.050) & (0.064)
& \textbf{(0.037)} & (0.116) & (0.090)
& (0.050) & (0.042) & (0.048)
& (0.075) & \textbf{(0.024)} & \textbf{(0.024)}\\

\addlinespace

SGAVS 1
& 0.850 & 0.838 & 0.861
& 0.582  & 0.655 & 0.653
& \textbf{0.850}  & 0.838 & \textbf{0.859}
& 0.957  & 0.956 &  0.952\\
& (0.045) & (0.026) & (0.041)
& (0.210) & (0.229) & (0.212)
& \textbf{(0.089)} & (0.043) & \textbf{(0.053)}
& (0.039) &(0.052) &  (0.052) \\

\addlinespace

SGAVS 2
& 0.827  & 0.880 & \textbf{0.896}
&  0.418 & 0.579 & 0.489
& 0.676  & 0.815 & 0.767
& 0.783  & 0.884 & 0.823 \\
& (0.086) & (0.051) & \textbf{(0.057)}
& (0.149) & (0.199) & (0.166)
& (0.129) & (0.074) & (0.096)
& (0.069) & (0.057) &  (0.063) \\

\bottomrule
\end{tabular}%
}
\end{threeparttable}
\end{table}

\begin{table}[H]
\centering
\caption{F1 scores based on posterior means for variance selection in the TVP model with $T=300$. Each entry reports the mean, with the standard deviation shown in parentheses below; boldface indicates methods whose performance is within around 1\% of the best-performing method in each configuration.}
\label{tab:F1 score.variance pm, T=300}
\scriptsize
\setlength{\tabcolsep}{4.2pt}
\renewcommand{\arraystretch}{1.05}

\begin{threeparttable}
\resizebox{\textwidth}{!}{%
\begin{tabular}{l*{12}{c}}
\toprule
& \multicolumn{3}{c}{Configuration 1}
& \multicolumn{3}{c}{Configuration 2}
& \multicolumn{3}{c}{Configuration 3}
& \multicolumn{3}{c}{Configuration 4} \\
\cmidrule(lr){2-4}
\cmidrule(lr){5-7}
\cmidrule(lr){8-10}
\cmidrule(lr){11-13}
& HS & GHS & AGHS
& HS & GHS & AGHS
& HS & GHS & AGHS
& HS & GHS & AGHS \\
\midrule

SAVS
& 0.586 & \textbf{0.918} & 0.903
&  0.328 & 0.758 & 0.711
& 0.471  & 0.837 & 0.792
& 0.344  &0.831 & 0.764 \\
& (0.154) & \textbf{(0.050)} & (0.062)
& (0.158) & (0.126) & (0.138)
& (0.120) & (0.064) & (0.081)
& (0.106) & (0.064) &  (0.070) \\

\addlinespace

GAVS
& 0.757 & 0.738 & 0.738
& 0.681  &\textbf{ 0.782} & 0.773
& 0.759 & 0.765 & 0.767
& 0.850 & \textbf{0.996} & \textbf{0.994} \\
& (0.078) & (0.063) & (0.063)
& (0.235) & \textbf{(0.080)} & (0.090)
& (0.113) & (0.034) & (0.036)
& (0.129) & \textbf{(0.028)} &  \textbf{(0.034)} \\

\addlinespace

SGAVS 1
&  0.601 & 0.915 & \textbf{0.927}
& 0.310  & \textbf{0.776} & 0.727
& 0.481  & \textbf{0.870} & 0.848
& 0.356 & 0.880 & 0.838 \\
& (0.162) & (0.047) & \textbf{(0.054)}
& (0.172) & \textbf{(0.139)} & (0.160)
& (0.133) & \textbf{(0.063)} & (0.078)
& (0.111) & (0.059) &  (0.076) \\

\addlinespace

SGAVS 2
& 0.584  & 0.912 & 0.897
& 0.307  & 0.744 & 0.690
&  0.462 &0.832 & 0.786
& 0.338 & 0.830 & 0.762 \\
& (0.154) & (0.053) & (0.065)
& (0.167) & (0.142) & (0.149)
& (0.126) & (0.067) & (0.084)
& (0.107) & (0.066) & (0.072)  \\

\bottomrule
\end{tabular}%
}
\end{threeparttable}
\end{table}

\begin{table}[H]
\centering
\caption{Group F1 scores based on posterior means over replications in the TVP model with sample size $T = 300$. Each entry reports the mean, with the standard deviation shown in parentheses below; boldface indicates methods whose performance is within around 1\% of the best-performing method in each configuration.}
\label{tab:group F1 score pm.T=300}
\scriptsize
\setlength{\tabcolsep}{4.2pt}
\renewcommand{\arraystretch}{1.05}

\begin{threeparttable}
\resizebox{\textwidth}{!}{%
\begin{tabular}{l*{12}{c}}
\toprule
& \multicolumn{3}{c}{Configuration 1}
& \multicolumn{3}{c}{Configuration 2}
& \multicolumn{3}{c}{Configuration 3}
& \multicolumn{3}{c}{Configuration 4} \\
\cmidrule(lr){2-4}
\cmidrule(lr){5-7}
\cmidrule(lr){8-10}
\cmidrule(lr){11-13}
& HS & GHS & AGHS
& HS & GHS & AGHS
& HS & GHS & AGHS
& HS & GHS & AGHS \\
\midrule

SAVS
&0.916  & \textbf{0.974} & \textbf{0.980}
& 0.864 & 0.890  & \textbf{0.919}
& 0.960 & \textbf{0.990} & \textbf{0.990}
& 0.865 & \textbf{0.992}& 0.977 \\
& (0.099) & \textbf{(0.067)} & \textbf{(0.057)}
& (0.108) & (0.100) & \textbf{(0.097)}
& (0.073) & \textbf{(0.041)} & \textbf{(0.039)}
& (0.100) & \textbf{(0.031)} &  (0.052) \\

\addlinespace

GAVS
& 0.935  & 0.954 & 0.966
& 0.851  & 0.860 & 0.870
& 0.966 & \textbf{0.982}  & \textbf{0.986}
&  0.950 &  \textbf{0.997} & \textbf{0.995} \\
& (0.094) & (0.084) & (0.074)
& (0.110) & (0.092) & (0.095)
& (0.074) & \textbf{(0.057)} & \textbf{(0.051)}
& (0.075) & \textbf{(0.020) }&  \textbf{(0.024)} \\

\addlinespace

SGAVS 1
& 0.929  & 0.928 & 0.960
& 0.829  & 0.841 & 0.863
& 0.958 & 0.966  & 0.976
& \textbf{0.994}  &\textbf{ 1.000} &  \textbf{1.000}\\
& (0.095) & (0.096) & (0.080)
& (0.124) & (0.105) & (0.101)
& (0.081) & (0.075) & (0.065)
& \textbf{(0.028)} & \textbf{(0.000 )}& \textbf{(0.000)}
\\

\addlinespace

SGAVS 2
&  0.931 & 0.940  & 0.960
& 0.824 & 0.850  & 0.863
& 0.962  & 0.968 & \textbf{0.982}
& \textbf{0.992} & \textbf{1.000} & \textbf{1.000 }\\
& (0.094) & (0.092) & (0.080)
& (0.128) & (0.102) & (0.101)
& (0.078) & (0.073) & \textbf{(0.057)}
& \textbf{(0.031)} & \textbf{(0.000)} & \textbf{(0.000)} \\

\bottomrule
\end{tabular}%
}
\end{threeparttable}
\end{table}

\subsection{TVP Simulation Results for \texorpdfstring{$T=500$}{T = 500}}
\label{appendix:T500sims}

Tables~\ref{tab:F1 score.static coefficient, T=500}
and~\ref{tab:F1 score.variance, T=500} report the average
F1 scores for static coefficient and variance selection
in the TVP model with $T=500$. For static coefficient
selection, SGAVS~1 achieves the highest F1 scores in
Configurations~3 and~4 and performs comparably to SGAVS~2
in Configuration~1. Its advantage over SAVS and SGAVS~2
is particularly pronounced under HS, suggesting that
incorporating group structure into the selection procedure
can partially compensate for the absence of group-specific
shrinkage in the prior. GAVS performs best in Configuration~2,
where static coefficient selection remains challenging
across all procedures. For variance selection, SAVS and
SGAVS~2 perform similarly and consistently outperform
GAVS and SGAVS~1 in Configurations~1 and~3. In
Configuration~4, however, GAVS and SGAVS~1 achieve nearly
perfect variance selection under both GHS and AGHS.

Table~\ref{tab:group F1 score.T=500} highlights the
benefits of incorporating group structure into the
selection procedure. Both SGAVS procedures achieve
competitive group F1 scores in Configurations~1,~3
and~4, particularly under GHS and AGHS. The improvement
over SAVS is most pronounced in Configuration~4, where
SGAVS~1 increases the group F1 score from $0.890$ to
$0.979$ under GHS and from $0.846$ to $0.968$ under
AGHS. Configuration~2 is an exception, with SAVS
combined with GHS achieving the highest group F1 score.
Although the two SGAVS procedures exhibit similar group
selection accuracy across all four configurations,
their performance differs considerably at the individual
level. SGAVS~1 generally performs better for static
coefficient selection, whereas SGAVS~2 is more effective
for variance selection in Configurations~1 and~3.

Tables~\ref{tab:F1 score.static coefficient pm.T=500},
\ref{tab:F1 score.variance pm, T=500}
and~\ref{tab:group F1 score pm.T=500} present the
corresponding results based on posterior means.
Compared with $T=300$, increasing the sample size
generally improves variance and group selection, while
the gains in static coefficient selection are less
consistent. The improvement in variance selection is
particularly pronounced under HS for SAVS and both
SGAVS procedures. For instance, the variance F1 score
of SAVS increases from $0.586$ to $0.920$ in
Configuration~1 and from $0.328$ to $0.764$ in
Configuration~2. GAVS achieves perfect variance selection
under all three priors in Configuration~4. Group selection
is also highly accurate, with all four procedures achieving
F1 scores of at least $0.995$ under GHS and AGHS in
Configurations~1 and~3. Nevertheless, the relatively low
static coefficient F1 scores in Configuration~2, despite
high group F1 scores, highlight the difficulty of recovering
the sparsity structure within relevant groups.

Finally, Tables~\ref{tab:MAE.T=500} and~\ref{tab:RMSE.T=500}
report the MAE and RMSE, respectively. The MAE is generally
more sensitive to the choice of shrinkage prior than to
the selection procedure. GHS yields the lowest MAE in
Configurations~1,~2 and~4, whereas AGHS performs best
in Configuration~3. For a given prior, differences in
MAE across the four selection procedures are relatively
small. GAVS consistently achieves the lowest RMSE across
all configurations and priors, although its advantage
is modest, particularly in Configuration~1. Overall,
these results suggest that substantial differences in
selection accuracy do not necessarily translate into
comparable differences in MAE or RMSE.
\begin{table}[H]
\centering
\caption{Average F1 scores for static-coefficient selection in the TVP model with sample size $T = 500$. Each entry reports the mean, with the standard deviation shown in parentheses below; boldface indicates methods whose performance is within around 1\% of the best-performing method in each configuration.}
\label{tab:F1 score.static coefficient, T=500}
\scriptsize
\setlength{\tabcolsep}{4.2pt}
\renewcommand{\arraystretch}{1.05}

\begin{threeparttable}
\resizebox{\textwidth}{!}{%
\begin{tabular}{l*{12}{c}}
\toprule
& \multicolumn{3}{c}{Configuration 1}
& \multicolumn{3}{c}{Configuration 2}
& \multicolumn{3}{c}{Configuration 3}
& \multicolumn{3}{c}{Configuration 4} \\
\cmidrule(lr){2-4}
\cmidrule(lr){5-7}
\cmidrule(lr){8-10}
\cmidrule(lr){11-13}
& HS & GHS & AGHS
& HS & GHS & AGHS
& HS & GHS & AGHS
& HS & GHS & AGHS \\
\midrule

SAVS
& 0.560  & 0.796 & 0.754
&  0.313  & 0.562 & 0.425
& 0.488  & 0.740 & 0.645
& 0.612  & 0.867 & 0.744 \\
& (0.064) & (0.031) & (0.056)
& (0.099) & (0.177) & (0.144)
& (0.075) & (0.068) & (0.079)
& (0.049) & (0.039) &  (0.048) \\

\addlinespace

GAVS
& 0.628  & 0.750 & 0.750
& 0.674  & 0.667 & \textbf{0.691}
& 0.682  & 0.752 & 0.757
& 0.757  & 0.916 & 0.919 \\
& (0.046) & (0.032) & (0.043)
& (0.128) & (0.171) & \textbf{(0.145)}
& (0.042) & (0.052) & (0.040)
& (0.031) & (0.036) &  (0.033) \\

\addlinespace

SGAVS 1
& 0.762  & \textbf{0.809} & \textbf{0.809}
&  0.465 & 0.645 & 0.582
& 0.730  & \textbf{0.787} & \textbf{0.781}
& 0.871 & \textbf{0.950} &  0.928\\
& (0.050) & \textbf{(0.018)} & \textbf{(0.037)}
& (0.169) & (0.204) & (0.194)
& (0.071) & \textbf{(0.066)} & \textbf{(0.062)}
& (0.027) & \textbf{(0.041)} &  (0.041) \\

\addlinespace

SGAVS 2
&  0.600 & \textbf{0.813 } & 0.775
& 0.310  & 0.562 & 0.423
& 0.512  & 0.751 & 0.658
& 0.635  & 0.880 & 0.758 \\
& (0.072) & \textbf{(0.032)} & (0.059)
& (0.113) & (0.184) & (0.153)
& (0.084) & (0.072) & (0.084)
& (0.051) & (0.041) &  (0.050) \\

\bottomrule
\end{tabular}%
}
\end{threeparttable}
\end{table}

\begin{table}[H]
\centering
\caption{Average F1 scores for variance selection in the TVP model with sample size $T = 500$. Each entry reports the mean, with the standard deviation shown in parentheses below; boldface indicates methods whose performance is within around 1\% of the best-performing method in each configuration.}
\label{tab:F1 score.variance, T=500}
\scriptsize
\setlength{\tabcolsep}{4.2pt}
\renewcommand{\arraystretch}{1.05}

\begin{threeparttable}
\resizebox{\textwidth}{!}{%
\begin{tabular}{l*{12}{c}}
\toprule
& \multicolumn{3}{c}{Configuration 1}
& \multicolumn{3}{c}{Configuration 2}
& \multicolumn{3}{c}{Configuration 3}
& \multicolumn{3}{c}{Configuration 4} \\
\cmidrule(lr){2-4}
\cmidrule(lr){5-7}
\cmidrule(lr){8-10}
\cmidrule(lr){11-13}
& HS & GHS & AGHS
& HS & GHS & AGHS
& HS & GHS & AGHS
& HS & GHS & AGHS \\
\midrule

SAVS
& 0.933  & 0.925 & \textbf{0.966}
& 0.894  & \textbf{0.923} & \textbf{0.918}
& 0.904 & 0.917 & \textbf{0.931}
& 0.876 & 0.949 &  0.923\\
& (0.023) & (0.020) & \textbf{(0.017)}
& (0.049) & \textbf{(0.033)} & \textbf{(0.042)}
& (0.036) & (0.024) & \textbf{(0.030)}
& (0.032) & (0.019) &  (0.028) \\

\addlinespace

GAVS
& 0.667  & 0.696 & 0.696
& 0.726 & 0.743 & 0.735
& 0.730  & 0.749 & 0.748
& 0.869  & \textbf{0.996} & \textbf{0.990} \\
& (0.018) & (0.010) & (0.013)
& (0.042) & (0.052) & (0.046)
& (0.011) & (0.003) & (0.002)
& (0.033) & \textbf{(0.004)} & \textbf{ (0.008)} \\

\addlinespace

SGAVS 1
& 0.846  & 0.819 & 0.864
& 0.904  & 0.902 & 0.912
& 0.868  & 0.843 & 0.877
& 0.964  & \textbf{0.991} & 0.982 \\
& (0.020) & (0.025) & (0.016)
& (0.029) & (0.021) & (0.024)
& (0.019) & (0.022) & (0.016)
& (0.013) & \textbf{(0.005)} &  (0.010) \\

\addlinespace

SGAVS 2
& 0.957 & 0.926 & \textbf{0.969}
& 0.889 & \textbf{0.913}& 0.906
& 0.920 & 0.917 & \textbf{0.933}
& 0.906 & 0.951 & 0.928 \\
& (0.021) & (0.020) & \textbf{(0.017)}
& (0.053) & \textbf{(0.034)} & (0.046)
& (0.036) & (0.024) & \textbf{(0.030)}
& (0.032) & (0.019) &  (0.028) \\

\bottomrule
\end{tabular}%
}
\end{threeparttable}
\end{table}

\begin{table}[H]
\centering
\caption{Average Group F1 scores over replications in the TVP model with sample size $T = 500$. Each entry reports the mean, with the standard deviation shown in parentheses below; boldface indicates methods whose performance is within around 1\% of the best-performing method in each configuration.}
\label{tab:group F1 score.T=500}
\scriptsize
\setlength{\tabcolsep}{4.2pt}
\renewcommand{\arraystretch}{1.05}

\begin{threeparttable}
\resizebox{\textwidth}{!}{%
\begin{tabular}{l*{12}{c}}
\toprule
& \multicolumn{3}{c}{Configuration 1}
& \multicolumn{3}{c}{Configuration 2}
& \multicolumn{3}{c}{Configuration 3}
& \multicolumn{3}{c}{Configuration 4} \\
\cmidrule(lr){2-4}
\cmidrule(lr){5-7}
\cmidrule(lr){8-10}
\cmidrule(lr){11-13}
& HS & GHS & AGHS
& HS & GHS & AGHS
& HS & GHS & AGHS
& HS & GHS & AGHS \\
\midrule

SAVS
& 0.756  & 0.929 & 0.897
& 0.882  & \textbf{0.951} & \textbf{0.942}
& 0.788  & 0.942 & 0.910
& 0.687  & 0.890 & 0.846 \\
& (0.030) & (0.034) & (0.033)
& (0.042) & \textbf{(0.049)} & \textbf{(0.034)}
& (0.036) & (0.029) & (0.032)
& (0.012) & (0.035) &  (0.036) \\

\addlinespace

GAVS
& 0.861  & 0.961 & 0.964
& 0.932  & 0.932 & \textbf{0.944}
&  0.898 & 0.971 & 0.973
&  0.740 & 0.932 & 0.928 \\
& (0.038) & (0.031) & (0.026)
& (0.056) & (0.068) & \textbf{(0.060)}
& (0.037) & (0.022) & (0.019)
& (0.029) & (0.031) &  (0.032) \\

\addlinespace

SGAVS 1
& 0.938  & \textbf{0.987} & \textbf{0.985}
&  0.920 & 0.903 & 0.923
& 0.959  & \textbf{0.992} & \textbf{0.990}
& 0.835 & \textbf{0.979} & \textbf{0.968} \\
& (0.032) & \textbf{(0.028)} & \textbf{(0.026)}
& (0.075) & (0.085) & (0.076)
& (0.022 )& \textbf{(0.020)} & \textbf{(0.012)}
& (0.039) & \textbf{(0.017)} &  \textbf{(0.020)} \\

\addlinespace

SGAVS 2
&  0.928 & \textbf{0.984} & \textbf{0.983}
& 0.920  & 0.910 & 0.920
& 0.952 & \textbf{0.989} & \textbf{0.989}
& 0.818  & \textbf{0.972} &  0.963\\
& (0.034) & \textbf{(0.029)} & \textbf{(0.027)}
& (0.075) & (0.083) & (0.077)
& (0.025) & \textbf{(0.019)} & \textbf{(0.012)}
& (0.040) & \textbf{(0.020)} & (0.023)\\

\bottomrule
\end{tabular}%
}
\end{threeparttable}
\end{table}

\begin{table}[H]
\centering
\caption{F1 scores based on posterior means for static-coefficients selection in the TVP model with $T=500$. Each entry reports the mean, with the standard deviation shown in parentheses below; boldface indicates methods whose performance is within around 1\% of the best-performing method in each configuration.}
\label{tab:F1 score.static coefficient pm.T=500}
\scriptsize
\setlength{\tabcolsep}{4.2pt}
\renewcommand{\arraystretch}{1.05}

\begin{threeparttable}
\resizebox{\textwidth}{!}{%
\begin{tabular}{l*{12}{c}}
\toprule
& \multicolumn{3}{c}{Configuration 1}
& \multicolumn{3}{c}{Configuration 2}
& \multicolumn{3}{c}{Configuration 3}
& \multicolumn{3}{c}{Configuration 4} \\
\cmidrule(lr){2-4}
\cmidrule(lr){5-7}
\cmidrule(lr){8-10}
\cmidrule(lr){11-13}
& HS & GHS & AGHS
& HS & GHS & AGHS
& HS & GHS & AGHS
& HS & GHS & AGHS \\
\midrule

SAVS
&  0.803 & \textbf{0.890} & \textbf{0.896}
& 0.377 & 0.550 & 0.466
& 0.662 & 0.801 & 0.761
& 0.761  & 0.890 &  0.821\\
& (0.108) & \textbf{(0.056)} & \textbf{(0.068)}
& (0.169) & (0.235) & (0.204)
& (0.118) & (0.109) & (0.110)
& (0.077) & (0.065) & (0.071)\\

\addlinespace

GAVS
& 0.769  & 0.822 & 0.801
& \textbf{0.735}  & 0.701 & 0.721
& 0.781  & 0.810 & 0.794
& 0.959  & \textbf{0.994} & \textbf{0.996}\\
& (0.071) & (0.034) & (0.058)
& \textbf{(0.197)} & (0.236) & (0.225)
& (0.061) & (0.063) & (0.060)
& (0.075) & \textbf{(0.034)} & \textbf{(0.028)} \\

\addlinespace

SGAVS 1
& 0.844  & 0.846 & 0.848
& 0.513  & 0.622 & 0.603
& \textbf{0.835}  & 0.817 & \textbf{0.841}
& 0.948  & 0.954 &  0.945\\
& (0.066) & (0.041) & (0.046)
& (0.246) & (0.267) & (0.260)
& \textbf{(0.086)} & (0.087) & \textbf{(0.075)}
& (0.056) & (0.062) &  (0.059) \\

\addlinespace

SGAVS 2
& 0.800  & \textbf{0.889} & \textbf{0.892}
& 0.351 & 0.545 & 0.442
& 0.658  & 0.799 & 0.751
& 0.774  & 0.891 & 0.822 \\
& (0.109) & \textbf{(0.057)} & \textbf{(0.068)}
& (0.175) & (0.236) & (0.206)
& (0.123) & (0.110) & (0.119)
& (0.082) & (0.066) &  (0.071) \\

\bottomrule
\end{tabular}%
}
\end{threeparttable}
\end{table}

\begin{table}[H]
\centering
\caption{F1 scores based on posterior means for variance selection in the TVP model with $T=500$. Each entry reports the mean, with the standard deviation shown in parentheses below; boldface indicates methods whose performance is within around 1\% of the best-performing method in each configuration.}
\label{tab:F1 score.variance pm, T=500}
\scriptsize
\setlength{\tabcolsep}{4.2pt}
\renewcommand{\arraystretch}{1.05}

\begin{threeparttable}
\resizebox{\textwidth}{!}{%
\begin{tabular}{l*{12}{c}}
\toprule
& \multicolumn{3}{c}{Configuration 1}
& \multicolumn{3}{c}{Configuration 2}
& \multicolumn{3}{c}{Configuration 3}
& \multicolumn{3}{c}{Configuration 4} \\
\cmidrule(lr){2-4}
\cmidrule(lr){5-7}
\cmidrule(lr){8-10}
\cmidrule(lr){11-13}
& HS & GHS & AGHS
& HS & GHS & AGHS
& HS & GHS & AGHS
& HS & GHS & AGHS \\
\midrule

SAVS
& 0.920 & \textbf{0.975} & \textbf{0.985}
& 0.764 & \textbf{0.940} & 0.929
& 0.809  & \textbf{0.953} & 0.945
& 0.726  & 0.951 & 0.927 \\
& (0.060) & \textbf{(0.028)} & \textbf{(0.021)}
& (0.103) & \textbf{(0.043)} & (0.051)
& (0.072) & \textbf{(0.038)} & (0.043)
& (0.080) & (0.028) &  (0.038) \\

\addlinespace

GAVS
& 0.706 & 0.698 & 0.699
& 0.758  & 0.760 & 0.748
& 0.756  & 0.750 & 0.750
&  \textbf{1.000} & \textbf{1.000} & \textbf{1.000} \\
& (0.037) & (0.019) & (0.023)
& (0.069) & (0.069) & (0.066)
& (0.023) & (0.009) & (0.009)
& \textbf{(0.000)} & \textbf{(0.000)} &  \textbf{(0.000)} \\

\addlinespace

SGAVS 1
&  0.935 & 0.918 & 0.958
& 0.768  & \textbf{0.943} & \textbf{0.941}
& 0.835  & 0.932 & \textbf{0.958}
& 0.751 & 0.981 & 0.972 \\
& (0.056) & (0.043) & (0.034)
& (0.108) & \textbf{(0.041)} & \textbf{(0.046)}
& (0.070) & (0.038) & \textbf{(0.031)}
& (0.080) & (0.019) &  (0.024) \\

\addlinespace

SGAVS 2
& 0.920  & \textbf{0.975} & \textbf{0.984}
& 0.753  & 0.929 & 0.915
& 0.809 &\textbf{0.953} & 0.945
& 0.726 & 0.951 & 0.927 \\
& (0.060) & \textbf{(0.028)} & \textbf{(0.022)}
& (0.105) & (0.044) & (0.056)
& (0.072) & \textbf{(0.038)} & (0.043)
& (0.081) & (0.028) & (0.039)  \\

\bottomrule
\end{tabular}%
}
\end{threeparttable}
\end{table}

\begin{table}[H]
\centering
\caption{Group F1 scores based on posterior means over replications in the TVP model with sample size $T = 500$. Each entry reports the mean, with the standard deviation shown in parentheses below; boldface indicates methods whose performance is within around 1\% of the best-performing method in each configuration.}
\label{tab:group F1 score pm.T=500}
\scriptsize
\setlength{\tabcolsep}{4.2pt}
\renewcommand{\arraystretch}{1.05}

\begin{threeparttable}
\resizebox{\textwidth}{!}{%
\begin{tabular}{l*{12}{c}}
\toprule
& \multicolumn{3}{c}{Configuration 1}
& \multicolumn{3}{c}{Configuration 2}
& \multicolumn{3}{c}{Configuration 3}
& \multicolumn{3}{c}{Configuration 4} \\
\cmidrule(lr){2-4}
\cmidrule(lr){5-7}
\cmidrule(lr){8-10}
\cmidrule(lr){11-13}
& HS & GHS & AGHS
& HS & GHS & AGHS
& HS & GHS & AGHS
& HS & GHS & AGHS \\
\midrule

SAVS
& 0.972  & \textbf{0.997} & \textbf{0.997}
& 0.950 & 0.970 & \textbf{0.990 }
& 0.981 & \textbf{0.998} & \textbf{0.995}
& 0.902 & \textbf{0.997} & 0.987 \\
& (0.067) & \textbf{(0.020)} & \textbf{(0.020)}
& (0.087) & (0.071) & \textbf{(0.043)}
& (0.052) & \textbf{(0.014)} & \textbf{(0.024)}
& (0.101) & \textbf{(0.020)} &  (0.041) \\

\addlinespace

GAVS
& \textbf{0.989}  &\textbf{ 0.996 }& \textbf{0.996}
& 0.914  & 0.910 & 0.928
& \textbf{0.995} & \textbf{0.998}  & \textbf{1.000}
& 0.961 &  \textbf{1.000} & \textbf{1.000} \\
& \textbf{(0.043)} & \textbf{(0.028)} & \textbf{(0.028)}
& (0.099) & (0.100) & (0.096)
& \textbf{(0.028)} & \textbf{(0.020)} & \textbf{(0.000)}
& (0.073) & \textbf{(0.000)} &  \textbf{(0.000)} \\

\addlinespace

SGAVS 1
&\textbf{ 0.992}  & \textbf{0.996} & \textbf{0.996}
& 0.910  & 0.900 & 0.922
&\textbf{0.998} &\textbf{ 0.996} &\textbf{ 1.000} 
& \textbf{0.995}  & \textbf{1.000} &  \textbf{1.000}\\
& \textbf{(0.039)} & \textbf{(0.028)} & \textbf{(0.028)}
& (0.100) & (0.100) & (0.098)
& \textbf{(0.020)} & \textbf{(0.028)} & \textbf{(0.000)}
& \textbf{(0.024)} & \textbf{(0.000)} & \textbf{ (0.000)
} \\

\addlinespace

SGAVS 2
& \textbf{ 0.990} & \textbf{0.996 }& \textbf{0.996}
& 0.900   & 0.904  & 0.916
& \textbf{0.998}  & \textbf{0.998} & \textbf{0.998}
& \textbf{0.994} & \textbf{1.000} &  \textbf{1.000} \\
& \textbf{(0.043)} & \textbf{(0.028)} &  \textbf{(0.028)}
& (0.100) & (0.100) & (0.099)
& \textbf{(0.020)} & \textbf{(0.020 )} & \textbf{(0.020)}
& \textbf{(0.028 )}& \textbf{(0.000)} &  \textbf{(0.000)} \\

\bottomrule
\end{tabular}%
}
\end{threeparttable}
\end{table}

\begin{table}[H]
\centering
\caption{Average MAE over replications in the TVP model with sample size $T = 500$. Each entry reports the mean, with the standard deviation shown in parentheses below; boldface indicates methods whose performance is within around 1\% of the best-performing method in each configuration.}
\label{tab:MAE.T=500}
\scriptsize
\setlength{\tabcolsep}{4.2pt}
\renewcommand{\arraystretch}{1.05}

\begin{threeparttable}
\resizebox{\textwidth}{!}{%
\begin{tabular}{l*{12}{c}}
\toprule
& \multicolumn{3}{c}{Configuration 1}
& \multicolumn{3}{c}{Configuration 2}
& \multicolumn{3}{c}{Configuration 3}
& \multicolumn{3}{c}{Configuration 4} \\
\cmidrule(lr){2-4}
\cmidrule(lr){5-7}
\cmidrule(lr){8-10}
\cmidrule(lr){11-13}
& HS & GHS & AGHS
& HS & GHS & AGHS
& HS & GHS & AGHS
& HS & GHS & AGHS \\
\midrule

SAVS
& 0.103  & \textbf{0.072} & 0.084
& 0.039  & \textbf{0.033} & 0.036
& 0.079  & 0.066 & \textbf{0.063}
& 0.126  & 0.085 & 0.108 \\
& (0.013) & \textbf{(0.012)} & (0.012)
& (0.004) & \textbf{(0.004)} & (0.004)
& (0.009) & (0.009) & \textbf{(0.010)}
& (0.013) & (0.013) &  (0.013) \\

\addlinespace

GAVS
& 0.103  & \textbf{0.073} & 0.084
& 0.038  & \textbf{0.033} & 0.035
& 0.078 & 0.066 & \textbf{0.063}
& 0.122  & \textbf{0.083} & 0.105 \\
& (0.013) & \textbf{(0.012)} & (0.012)
& (0.004) & \textbf{(0.004)} & (0.004)
& (0.009) & (0.009) & \textbf{(0.010)}
& (0.013) & \textbf{(0.013)} &  (0.013) \\

\addlinespace

SGAVS 1
&  0.101  & \textbf{0.072} & 0.084
& 0.038  & \textbf{0.033} &  0.036
& 0.077 & 0.066 & \textbf{0.062}
& 0.122  & \textbf{0.083} & 0.105\\
& (0.013) & \textbf{(0.012)} & (0.012)
& (0.004) & \textbf{(0.004)} & (0.004)
& (0.009) & (0.009) & \textbf{(0.010)}
& (0.013) & \textbf{(0.013)} &  (0.013) \\

\addlinespace

SGAVS 2
& 0.102  & \textbf{0.072} & 0.084
& 0.038 & \textbf{0.033} & 0.036
&  0.078 & 0.065 & \textbf{0.063}
& 0.124  & \textbf{0.084} &  0.107\\
& (0.013) & \textbf{(0.012)} & (0.012)
& (0.004) & \textbf{(0.004)} & (0.004)
& (0.009) & (0.009) & \textbf{(0.010)}
& (0.013) & \textbf{(0.013)} &  (0.013) \\

\bottomrule
\end{tabular}%
}
\end{threeparttable}
\end{table}

\begin{table}[H]
\centering
\caption{Average RMSE over replications in the TVP model with sample size $T = 500$. Each entry reports the mean, with the standard deviation shown in parentheses below; boldface indicates methods whose performance is within around 1\% of the best-performing method in each configuration.}
\label{tab:RMSE.T=500}
\scriptsize
\setlength{\tabcolsep}{4.2pt}
\renewcommand{\arraystretch}{1.05}

\begin{threeparttable}
\resizebox{\textwidth}{!}{%
\begin{tabular}{l*{12}{c}}
\toprule
& \multicolumn{3}{c}{Configuration 1}
& \multicolumn{3}{c}{Configuration 2}
& \multicolumn{3}{c}{Configuration 3}
& \multicolumn{3}{c}{Configuration 4} \\
\cmidrule(lr){2-4}
\cmidrule(lr){5-7}
\cmidrule(lr){8-10}
\cmidrule(lr){11-13}
& HS & GHS & AGHS
& HS & GHS & AGHS
& HS & GHS & AGHS
& HS & GHS & AGHS \\
\midrule

SAVS
& \textbf{3.416}  & \textbf{3.409} & \textbf{3.393}
& 2.153  & 2.144 & \textbf{2.131}
& 2.941  & 2.919 & 2.915
& 3.966  & 3.884 & 3.921 \\
& \textbf{(0.778)} & \textbf{(0.750)} & \textbf{(0.765)}
& (0.422) & (0.413) & \textbf{(0.421)}
& (0.596) & (0.597) & (0.602)
& (0.830) & (0.806) &  (0.821) \\
\addlinespace

GAVS
&  \textbf{3.408} & \textbf{3.405} & \textbf{3.385}
&  \textbf{2.121} & \textbf{2.117} & \textbf{2.112}
& 2.906  & 2.897 & \textbf{2.886}
&  3.914 & \textbf{3.844} & \textbf{3.875} \\
& \textbf{(0.776)} & \textbf{(0.747)} & \textbf{(0.765)}
& \textbf{(0.414)} & \textbf{(0.402)} & \textbf{(0.409)}
& (0.600) & (0.596) & \textbf{(0.603)}
& (0.808) & \textbf{(0.789)} & \textbf{ (0.802)} \\

\addlinespace

SGAVS 1
& \textbf{3.416}  & \textbf{3.412} & \textbf{3.393}
& 2.177  & 2.174 & 2.162
& 2.920  & 2.910 & 2.899
& 3.929  & \textbf{3.862} & 3.891 \\
& \textbf{(0.778)} & \textbf{(0.748)} & \textbf{(0.767)}
& (0.421) & (0.415) & (0.417)
& (0.600) & (0.595) & (0.603)
& (0.810) & \textbf{(0.791)} &  (0.803) \\

\addlinespace

SGAVS 2
&  3.420 & \textbf{3.414} & \textbf{3.398}
&  2.216 & 2.195 & 2.198
& 2.953  & 2.929 & 2.927
& 3.970 & 3.892 & 3.929 \\
& (0.781) & \textbf{(0.750)} & \textbf{(0.771)}
& (0.432) & (0.422) & (0.431)
& (0.596) & (0.596) & (0.602)
& (0.829) & (0.806) & (0.821)  \\

\bottomrule
\end{tabular}%
}
\end{threeparttable}
\end{table}

\section{Data Description}
\label{app:Data}

\begin{table}[!htbp]
\centering
\caption{Economic blocks and transformations of the FRED-QD covariates.}
\label{tab:fredqd-blocks}
\small
\setlength{\tabcolsep}{4pt}
\renewcommand{\arraystretch}{1.12}
\begin{tabular}{p{0.21\textwidth}p{0.47\textwidth}p{0.24\textwidth}}
\toprule
\textbf{Economic block} & \textbf{Covariates} & \textbf{Transformation} \\
\midrule

Industrial production
& Total industrial production (\texttt{INDPRO}), industrial production of final products (\texttt{IPFINAL}), and industrial production of materials (\texttt{IPMAT})
& $100\Delta\log(x_t)$ \\

Employment and unemployment
& Total nonfarm payroll employment (\texttt{PAYEMS}), civilian unemployment rate (\texttt{UNRATE}), and average weekly manufacturing hours (\texttt{AWHMAN})
& $100\Delta\log(\mathrm{PAYEMS}_t)$; $\Delta\mathrm{UNRATE}_t$; $\mathrm{AWHMAN}_t$ \\

Housing
& Total housing starts (\texttt{HOUST}), housing starts for buildings with five or more units (\texttt{HOUST5F}), and new private housing permits (\texttt{PERMIT})
& $100\Delta\log(x_t)$ \\

Inventories, orders, and sales
& Real manufacturing and trade sales (\texttt{CMRMTSPLx}), real durable-goods new orders (\texttt{AMDMNOx}), and the inventories-to-sales ratio (\texttt{ISRATIOx})
& $100\Delta\log(\mathrm{CMRMTSPLx}_t)$; $100\Delta\log(\mathrm{AMDMNOx}_t)$; $\Delta\mathrm{ISRATIOx}_t$ \\

Prices
& PCE price index (\texttt{PCECTPI}), headline CPI (\texttt{CPIAUCSL}), and core CPI (\texttt{CPILFESL})
& $100\Delta^2\log(x_t)$ \\

Interest rates
& Effective federal funds rate (\texttt{FEDFUNDS}), 10-year Treasury rate (\texttt{GS10}), and Baa corporate yield spread relative to the 10-year Treasury rate (\texttt{BAA10YM})
& $\Delta\mathrm{FEDFUNDS}_t$; $\Delta\mathrm{GS10}_t$; $\mathrm{BAA10YM}_t$ \\

\bottomrule
\end{tabular}

\medskip
\begin{minipage}{0.94\textwidth}
\footnotesize
\emph{Notes:} A mnemonic ending in \texttt{x} denotes a series modified by the FRED-QD authors. The notation $\Delta$ denotes the first-difference operator, and transformations expressed in terms of $x_t$ are applied to each covariate in the corresponding block.
\end{minipage}
\end{table}

\end{document}